\documentclass[acmsmall,screen,nonacm]{acmart}

\setcopyright{none}
\acmJournal{PACMNET}

\usepackage{graphicx}
\usepackage{booktabs}
\usepackage{amsmath}
\usepackage{tikz}
\usepackage{afterpage}
\usepackage{wrapfig}
\usepackage{float}
\usepackage{enumitem}
\usepackage{algorithm}
\usepackage{algpseudocode}
\usepackage{array}
\usepackage{colortbl}

\newcommand{\sysname}{\emph{PULSE}}

\begin{document}
\title{\sysname{}: Memory Contention-Aware Resource Orchestration for Video Analytics on a Shared AI-RAN GPU}

\author{Donghyeon Kim}
\affiliation{%
  \institution{Korea University}
  \city{Seoul}
  \country{Republic of Korea}}

\author{Dongho Ham}
\affiliation{%
  \institution{Daegu Gyeongbuk Institute of Science and Technology}
  \city{Daegu}
  \country{Republic of Korea}}

\author{Jeongho Kwak}
\authornote{Corresponding author.}
\affiliation{%
  \institution{Korea University}
  \city{Seoul}
  \country{Republic of Korea}}

\begin{abstract}
AI-RAN enables low-latency video analytics (VA) by co-locating physical-layer (L1) processing and AI inference on a shared GPU. However, even with isolated GPU compute resources, AI inference disrupts latency-critical L1 processing through memory bandwidth contention. More importantly, AI configurations determine both the uplink workload and GPU interference experienced by L1 processing, creating a fundamental coupling overlooked by  existing MEC and AI-RAN GPU sharing platforms.
We present \sysname{}, a cross-layer resource orchestration system that jointly adapts radio resources, GPU partitioning, and per-UE AI configurations to protect L1 deadlines while maximizing application-level accuracy satisfaction under latency constraints. The key insight is to exploit the aggregate uplink transport block (TB) size per slot as a common control interface between AI resource orchestration and MAC scheduling. \sysname{} combines a QoS-aware joint resource planner that determines a memory contention-aware slot TB bound every second with a MAC scheduler that enforces the actual slot TB at slot granularity. 
On a real AI-RAN testbed with DGX Spark, O-RU and seven commercial smartphones, \sysname{} maintains an L1 deadline miss ratio of 0.17\% under both static and dynamic network conditions, reduces deadline misses by 96–99\% compared with adapted AI-RAN GPU sharing baselines, and improves accuracy requirement satisfaction by up to 32 percentage points over VA methods designed for MEC running on the same shared GPU.
\end{abstract}

\maketitle

\section{Introduction}
\label{sec:intro}

Physical AI, which moves and works in the real world, draws wide attention~\cite{agarwal2025cosmos, bjorck2025gr00t, geminirobotics2025}, and more than five million industrial robots are now in operation~\cite{ifr2026worldrobotics}.
These robots must see and judge their surroundings with cameras, but their on-board compute and battery cannot run large AI models in time (e.g., about 440~ms for one VLA inference on a Jetson Orin AGX~\cite{pohland2026offload}).
Instead, robots send their camera video over a wireless network to a nearby GPU server for \emph{video analytics} (VA)~\cite{acia2025machinevision}, and the result must return quickly (e.g., Gemini Robotics closes its observation-to-action loop in about 250~ms~\cite{geminirobotics2025}).

VA has mostly run on multi-access edge computing (MEC): the video crosses the uplink (UL) of the base station (BS) and is analyzed on a GPU server outside the BS.
Since the two stages are managed in different places, MEC struggles to meet the E2E latency\footnote{End-to-End latency: the time from capturing a frame at the robot to receiving its result.} requirement.
In a commercial 5G MEC, the satisfaction rate of a 150~ms requirement dropped to 26\%~\cite{yi2025arma}, and even when the two sides coordinate, the information exchange between them is slow~\cite{zhang2026smec}.

An AI-RAN BS runs the physical layer processing of uplink signals (L1 processing) and AI inference on the same GPU~\cite{kundu2026airan, airan2024vision}, so one BS can jointly decide the uplink that carries the video and the GPU that analyzes it~\cite{airan2026aionran}.
However, a UL slot arrives every 0.5~ms and must be processed within a fixed time (the L1 deadline); otherwise, all UEs (User Equipments) in the slot must resend their data, which adds communication latency.
Sizing the GPU's compute units (SMs) for L1 processing in the worst case leaves most of them idle and slows down AI inference, whereas giving AI more SMs makes L1 processing late.

We make three observations from measurements on a DGX Spark AI-RAN testbed (\S\ref{sec:motivation}).
\begin{enumerate}
    \item[\textbf{O1.}] \emph{AI inference slows L1 processing through shared memory bandwidth, even on separate SMs.} The more bandwidth the co-running AI uses, the smaller the slot TB (transport block, i.e., uplink data per slot) that L1 processing can finish within the L1 deadline, which we call the \emph{slot TB capacity} (e.g., 279~kbit $\rightarrow$ 90~kbit at 100~GB/s).
    \item[\textbf{O2.}] \emph{The AI side decides how much memory bandwidth AI uses and how much uplink data L1 processing must handle per slot.} Giving AI more SMs shortens inference but raises its memory bandwidth about 3$\times$ (from 8 to 36 SMs). A heavier model or a larger input needs more SMs. A higher bitrate sends more uplink data per slot (a larger slot TB) to L1 processing.
    \item[\textbf{O3.}] \emph{AI kernels can outlast a slot.} A single AI kernel can run longer than a 0.5~ms slot (up to 4.8~ms for YOLO26x 	\cite{jocher2026yolo}), and a new SM partition applies only to kernels launched after it, so the SMs cannot be re-partitioned slot by slot.
\end{enumerate}

\begin{wrapfigure}{r}{0.5\linewidth}
    \setlength{\abovecaptionskip}{2pt}
    \centering
    \includegraphics[width=\linewidth]{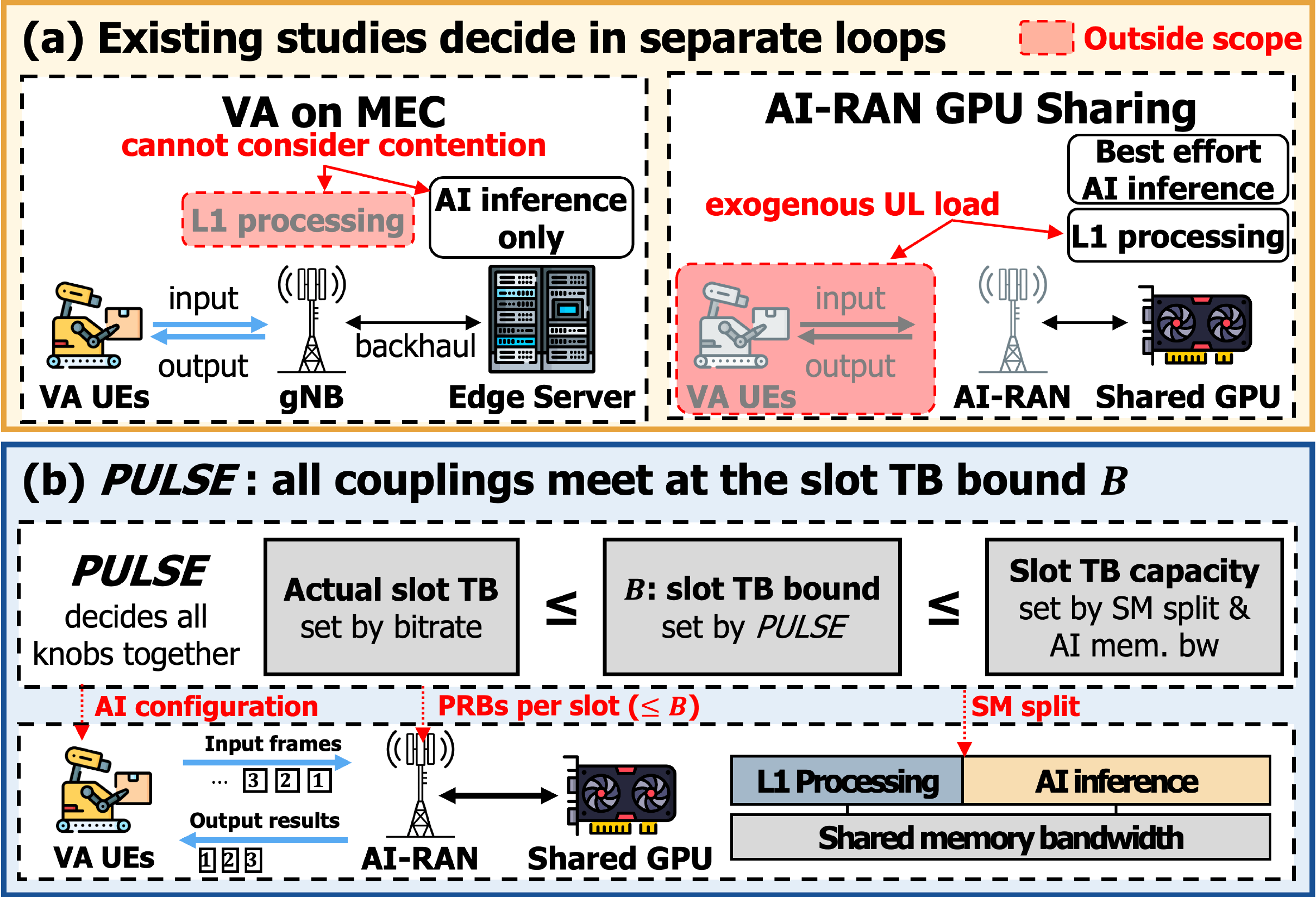}
    \caption{Existing studies vs.\ \sysname{}.}
    \label{fig:intro_compare}
    \Description{}
\end{wrapfigure}
Studies on MEC platforms adjust the bitrate, the AI model, and the MAC scheduler~\cite{jiang2018chameleon, yi2026pendulum, wu2026artic, xu2022tutti, yi2025arma, zhang2026smec}, but they assume that the inference server has the GPU to itself. On the other hand, studies on AI-RAN platforms partition the GPU~\cite{loschiavo2024yinyangran, shah2025caora, xue2026weaver, yao2026beaver, yet2026sla}, but they treat the UL traffic as an exogenous load that does not depend on AI.
Consequently, sizing L1 processing from measurements of L1 processing alone, as WEAVER~\cite{xue2026weaver} does, ignores AI-induced memory contention and causes L1 deadline misses, and delaying co-running AI kernels, as Beaver~\cite{yao2026beaver} does, can violate the latency requirement of VA.

Unlike the independent workloads considered in existing AI-RAN platforms, VA inherently couples L1 processing and AI inference: the uplink data are the input to AI inference.
AI-side decisions therefore affect both L1 processing demand through video bitrate and its capacity through memory bandwidth contention.
This leaves the following open question: \textbf{How should we jointly decide the radio resources, the GPU partitioning, and the AI configuration to meet both the L1 deadline and the latency and accuracy requirements of each UE?}

To answer this question, we present \sysname{}, whose key insight is that the slot TB connects these two sides of the coupling.
The GPU partitioning and AI configuration determine the slot TB capacity, while the MAC scheduler controls the actual slot TB.
\sysname{} therefore sets a \emph{slot TB bound} within this capacity and enforces it at the MAC scheduler (Fig.~\ref{fig:intro_compare}b), linking radio-side and AI-side decisions to protect L1 deadlines without worst-case SM provisioning.

\sysname{} realizes this idea with two components that follow the time-scale gap in O3: 

\begin{itemize}
    \item The \emph{QoS-aware joint resource planner} (\S\ref{sec:planner}) decides the bound, SMs, and AI configuration of each UE every second. It predicts L1 deadline misses with two offline profiles linked by memory bandwidth, and each UE's latency by simulating the UL and inference queues.
    \item The \emph{deadline-safe MAC scheduler} (\S\ref{sec:mac}) divides the PRBs in every slot so that the actual slot TB stays within the bound.
\end{itemize}

We then implement \sysname{} on a DGX Spark AI-RAN testbed with seven commercial smartphones. \sysname{} keeps L1 deadline misses at 0.17\% and raises accuracy requirement satisfaction by up to 32 percentage points (pp) over VA methods designed for MEC.
Moreover, it cuts L1 deadline misses by 96--99\% compared with their combinations with WEAVER and Beaver (\S\ref{sec:evaluations}).

Our contributions are as follows.
\begin{itemize}
    \item We experimentally characterize how GPU partitioning and AI configurations shape L1 processing demand and capacity through uplink traffic and memory bandwidth contention~(\S\ref{sec:motivation}).
    \item We design \sysname{} using the slot TB bound as a control interface to coordinate a QoS-aware joint resource planner and a deadline-safe MAC scheduler across time scales (\S\ref{sec:design}--\ref{sec:mac}).
    \item We implement \sysname{} on a real AI-RAN testbed (DGX Spark) with seven commercial smartphones and evaluate it against VA methods designed for MEC and their combinations with AI-RAN GPU sharing (\S\ref{sec:evaluations}).
\end{itemize}
\section{Background and Motivation}
\label{sec:motivation}

\begin{wrapfigure}{r}{0.4\linewidth}
    \setlength{\abovecaptionskip}{2pt}
    \centering
    \includegraphics[width=\linewidth]{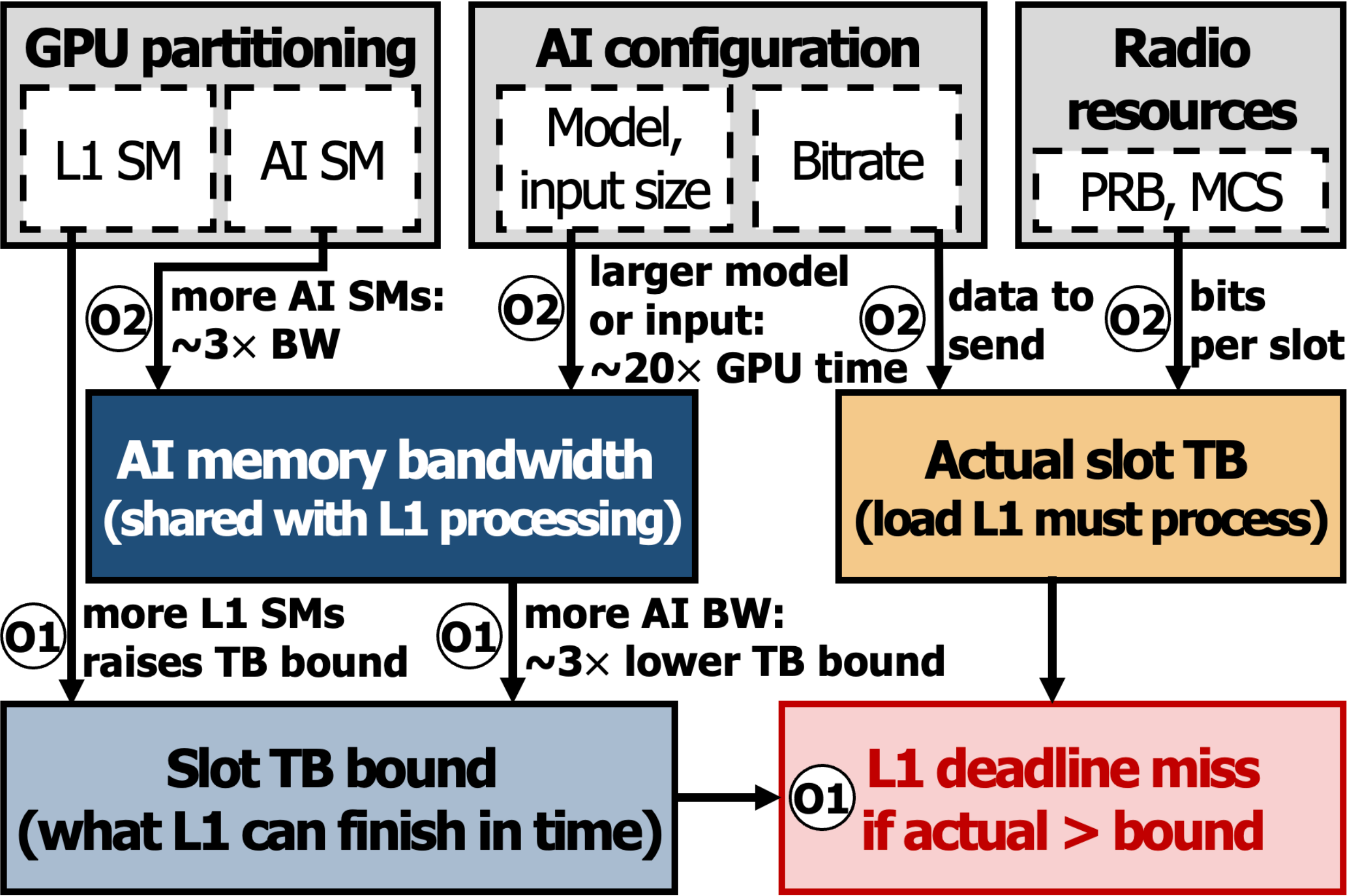}
    \caption{Finding map.}
    \label{fig:finding_map}
    \Description{}
    \vspace{-2\baselineskip}
\end{wrapfigure}
In this section, we first introduce how VA works on AI-RAN (\S\ref{sec:bg:primer}), and then explain each observation in Fig.~\ref{fig:finding_map} (\S\ref{sec:motiv:obs}) from measurements on our AI-RAN testbed.

\subsection{AI-RAN and Video Analytics Primer}
\label{sec:bg:primer}

\textbf{L1 processing on a GPU.}
AI-RAN runs the physical layer (L1) processing of the BS on a GPU~\cite{kundu2026airan, nvidia2026aerial}.
In the uplink, the GPU decodes the PUSCH\footnote{Physical Uplink Shared Channel, which carries the uplink data of the UEs.} of the UEs in every slot (0.5~ms), and the result must reach the upper layer (L2) within a fixed time, the L1 deadline; otherwise, the slot's data are dropped and retransmitted with HARQ.
Downlink L1 processing needs only a few SMs (2 on our DGX Spark, even for a full-band load of PRB 100\% and four UEs), so the other L1 kernels (e.g., PDSCH\footnote{Physical Downlink Shared Channel, which carries the downlink data to the UEs.}) run on 4 fixed SMs, which are included in the SMs of L1 processing.

\hspace{-0.4cm}
\textbf{Video analytics on AI-RAN.}
A UE (robot) encodes its camera video at a chosen bitrate and sends it over the uplink.
The AI-RAN node decodes the video, runs an AI model on it, and returns the result over the downlink.
Each UE has an accuracy requirement and an E2E latency requirement.
Since the AI inference result, such as bounding boxes, is much smaller than an uplink frame (24~B plus 12~B per box, below 1~kB, vs.\ 12.5--50~kB on average; Fig.~\ref{fig:motiv_acc}b) and the downlink latency stays stable unlike the uplink~\cite{zhang2026smec}, we focus on the uplink.

\hspace{-0.4cm}
\textbf{Control knobs.}
We consider three control knobs for serving VA on AI-RAN. The time scales of these knobs are discussed later.
(1) Radio resource: the PRBs and MCS levels that the MAC scheduler allocates to the UEs.
(2) GPU partitioning: the number of SMs allocated to L1 processing and to AI inference.
(3) AI configuration: the AI model, input size, and video bitrate chosen for each UE.

\subsection{Motivating Measurements}
\label{sec:motiv:setup}
\label{sec:motiv:obs}

\begin{figure}[t]
    \setlength{\abovecaptionskip}{2pt}
    \centering
    \includegraphics[width=\linewidth]{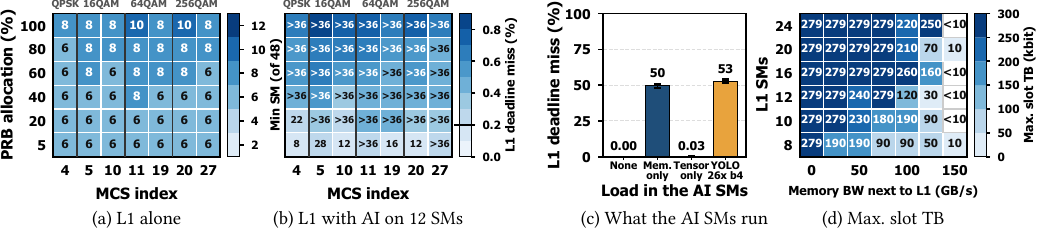}
    \caption{AI inference raises the minimum SMs of L1 processing (a, b) through memory bandwidth (c), which also lowers the slot TB capacity (d). ``$>$36'': not met even with 36 SMs.}
    \label{fig:motiv_ran_sm}
    \Description{}
    \vspace{-0.5\baselineskip}
\end{figure}

\begin{figure}[t]
    \setlength{\abovecaptionskip}{2pt}
    \centering
    \includegraphics[width=\linewidth]{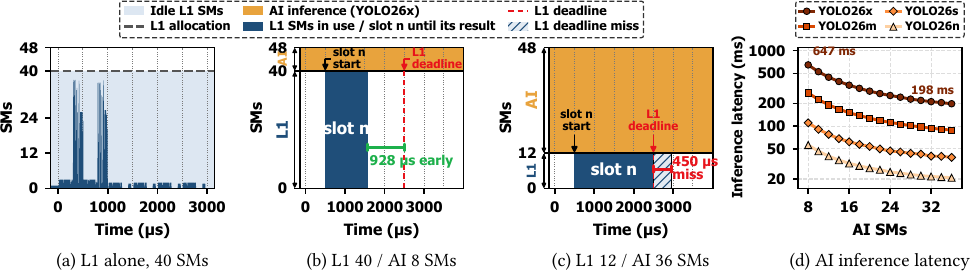}
    \caption{A static SM split either wastes SMs or misses the L1 deadline: (a) L1 processing alone uses few of its 40 SMs, (b) L1 40 / AI 8 meets the deadline but (d) slows YOLO26x, and (c) L1 12 / AI 36 misses it.}
    \label{fig:sm_alloc_problem}
    \Description{}
    \vspace{-0.5\baselineskip}
\end{figure}

\textbf{Setup.}
We use an NVIDIA DGX Spark (GB10 GPU, 48 SMs, 273~GB/s memory shared with the CPU) with NVIDIA Aerial for L1 processing and green contexts for the SM split \cite{nvidia2024green}.
Measurements that need a fixed uplink load use the TestMAC and RU emulator of Aerial (one cell, four UEs), and the others use our AI-RAN testbed (\S\ref{sec:implementation}).
A UL slot misses the L1 deadline if its PUSCH result does not reach L2 within 2~ms from the slot start~\cite{3gpp38214, yao2026beaver}.
As in prior work~\cite{xue2026weaver, yao2026beaver, loschiavo2024yinyangran}, the \emph{minimum SMs} of L1 processing are the fewest SMs that keep L1 deadline misses at or below 0.2\% of UL slots.
Accuracy is the F1 score against the most expensive configuration (YOLO26x, input 1280, 4~Mbps)~\cite{jiang2018chameleon, yi2025arma}.
Unless stated otherwise, AI inference runs YOLO26x (batch 4, input 1280), and Figs.~\ref{fig:sm_alloc_problem} and~\ref{fig:motiv_ran_sm}c use PRB 100\% and MCS 20.

\textbf{O1: AI inference slows L1 processing through shared memory bandwidth, even on separate SMs.}
\label{sec:motiv:ransm}
\emph{AI inference slows L1 processing even on separate SMs}: (1) L1 processing alone needs at most 10 of the 48 SMs for any PRB and MCS (Fig.~\ref{fig:motiv_ran_sm}a), yet (2) when it runs with AI inference on 12 SMs, it often misses the L1 deadline despite the other 36 SMs (Fig.~\ref{fig:motiv_ran_sm}b).
The root cause is memory bandwidth, not compute.
In Fig.~\ref{fig:motiv_ran_sm}c (L1 12 / AI 36 SMs), a synthetic tensor-only load causes almost no misses (0.03\%), whereas a memory-only load causes 50\%, close to YOLO26x itself (53\%).
Beaver~\cite{yao2026beaver} reports the same contention on HBM-based GPUs.
\emph{This contention lowers the slot TB capacity}: the largest \emph{slot TB} (total TB size of a UL slot) that L1 processing can finish within the L1 deadline (at most 0.2\% misses).
With 8 SMs, it drops from 279~kbit, the largest slot TB of the cell, to 90~kbit next to a 100~GB/s load (Fig.~\ref{fig:motiv_ran_sm}d).
\emph{In short, the minimum SMs and the slot TB capacity of L1 processing depend not only on the PRBs and MCS but also on the memory bandwidth of AI inference.}

\begin{figure}[H]
    \setlength{\abovecaptionskip}{2pt}
    \begin{minipage}[t]{0.245\linewidth}
        \centering
        \includegraphics[width=\linewidth]{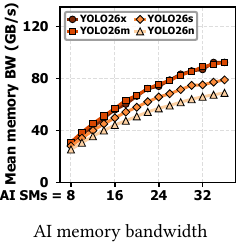}
        \caption{AI memory bandwidth vs.\ AI SMs.}
        \label{fig:motiv_membw}
        \Description{}
    \end{minipage}\hfill
    \begin{minipage}[t]{0.735\linewidth}
        \centering
        \includegraphics[width=\linewidth]{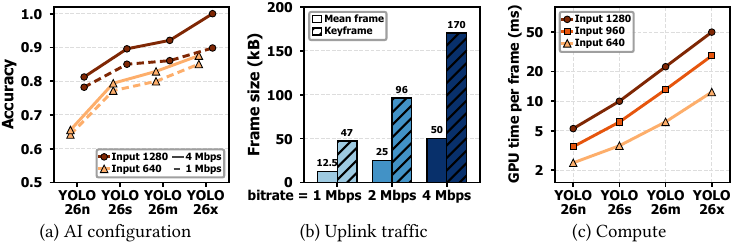}
        \caption{AI configurations with the same accuracy (a) put different loads on the uplink (b) and the GPU (c).}
        \label{fig:motiv_acc}
        \Description{}
    \end{minipage}
    \vspace{-0.5\baselineskip}
\end{figure}

\textbf{O2: The AI side decides how much memory bandwidth AI uses and how much uplink data L1 processing must handle per slot.}
{\em More AI SMs shorten the AI inference latency}: a YOLO26x batch takes 647~ms on 8 SMs but 198~ms on 36 SMs (Fig.~\ref{fig:sm_alloc_problem}d).
They also allow a larger, more accurate model with a longer GPU time\footnote{The time that the GPU takes to run AI inference on one frame (36 SMs and batch 4 in Fig.~\ref{fig:motiv_acc}c).} (Fig.~\ref{fig:motiv_acc}a, c).
However, more AI SMs raise the AI memory bandwidth from 25--31 to 69--92~GB/s (8 to 36 SMs; Fig.~\ref{fig:motiv_membw}), far above the 15--21~GB/s of L1 processing, lowering the slot TB capacity.
Hence, a static SM split either slows AI inference (L1 40 / AI 8; Fig.~\ref{fig:sm_alloc_problem}b, d) or misses the L1 deadline (L1 12 / AI 36; Fig.~\ref{fig:sm_alloc_problem}c).
\emph{A higher accuracy needs a higher bitrate, a larger model, or a larger input, and different combinations can reach the same accuracy}: YOLO26s at 4~Mbps and YOLO26x at 1~Mbps both reach 0.90 with input 1280 (Fig.~\ref{fig:motiv_acc}a).
However, each knob loads a different part.
(1) The bitrate loads L1 processing: from 1 to 4~Mbps, the mean frame grows 4$\times$ (12.5 to 50~kB; Fig.~\ref{fig:motiv_acc}b), and the slot TB grows with it.
(2) The model and input load AI inference: from YOLO26n/640 to YOLO26x/1280, the GPU time per frame grows about 20$\times$ (2.4 to 50~ms; Fig.~\ref{fig:motiv_acc}c).
This needs more SMs to meet the latency requirement, again lowering the slot TB capacity.
\emph{In short, the AI SMs and configuration are coupled: they set the AI memory bandwidth, which lowers the slot TB capacity, and the uplink data per slot, which must stay within it.}

\textbf{O3: AI kernels can outlast a slot.}
\label{sec:motiv:timescale}
{\em The load of L1 processing changes with the traffic of each slot}: with 40 SMs, it used up to 39 SMs only for tens of $\mu$s at a time, and 2.1 SMs on average (Fig.~\ref{fig:sm_alloc_problem}a).
Ideally, the SM split would follow this load.
However, a new split (e.g., MPS, green context) applies only to kernels launched after it, and one AI kernel can outlast a 0.5~ms slot (up to 4.8~ms for YOLO26x~\cite{villa2025x5g}, even on 36 SMs).
Thus, the SMs can change only on a time scale longer than a slot.
\emph{In short, once the SM split is set, it holds until the running AI kernels finish, so the actual slot TB must stay within the slot TB capacity of this split in every slot.}
\section{\sysname{} Design Overview}
\label{sec:design}

\sysname{} (Provisioning AI-RAN Resources for User-Level QoS-Sensitive inference with End-to-end targets) turns the observations of \S\ref{sec:motivation} into a framework that works on two time scales.
This section presents its goals and problem, the challenges and key ideas (\S\ref{sec:design:ideas}), and the architecture (\S\ref{sec:design:arch}).

\subsection{Goals and Problem}
\label{sec:design:goals}
\label{sec:design:problem}

\sysname{} has three goals, in priority order.
\begin{itemize}[leftmargin=*, nosep]
    \item \textbf{G1: L1 processing comes first.} L1 deadline misses lose the uplink data of every UE in that slot and force retransmissions, so \sysname{} meets the L1 deadline regardless of AI inference.
    \item \textbf{G2: Meet the VA latency requirement of each UE.} A late result is useless and wastes the radio and compute resources spent on it.
    \item \textbf{G3: Maximize accuracy within G1 and G2.} Accuracy varies from scene to scene, so we maximize it, not just meet it, to keep the requirement satisfied when accuracy fluctuates.
\end{itemize}

\hspace{-0.4cm}
\textbf{Control knobs.}
\sysname{} jointly decides three knobs (\S\ref{sec:bg:primer}) in each UL slot $n$:
(1) the AI configuration $c_u[n]$ (model, input size, and bitrate) of each UE $u \in \mathcal{U}$; 
(2) the GPU partitioning, i.e., $S_k[n]$ SMs for each AI task $k \in \mathcal{K}$ and $S_R[n] = N_{\mathrm{SM}} - \sum_k S_k[n]$ SMs for L1 processing, which include $S_0$ SMs fixed for the L1 kernels other than PUSCH; and 
(3) the radio resources, i.e., the grant $g_u[n]$ (PRBs and MCS) of each UE.
We write the decision as $\mathbf{x}[n] = (\{c_u[n]\}, \{S_k[n]\}, S_R[n], \{g_u[n]\})$.

\smallskip \smallskip
\begin{wrapfigure}{r}{0.40\linewidth}
    \vspace{-1\baselineskip}
    \begin{minipage}{\linewidth}
    \setlength{\abovedisplayskip}{0pt}\setlength{\belowdisplayskip}{0pt}
    \begin{gather}
        \max_{\{\mathbf{x}[n]\}}\; \min_{u} \left(a_u[n] - A_u\right), \label{eq:obj}\\
        \text{s.t.}\;\; l_u[n] \le L_u,\, \forall u, \label{eq:c_lat}\\
        \text{L1 deadline miss} \le \epsilon, \label{eq:c_miss}\\
        S_R[n] + \textstyle\sum_k S_k[n] \le N_{\mathrm{SM}},\, \forall n. \label{eq:c_sm}
    \end{gather}
    \end{minipage}
    \vspace{-1\baselineskip}
\end{wrapfigure}
\hspace{-0.4cm}
\textbf{Objective and constraints.}
The three goals lead to the problem on the right.
Eq.~\eqref{eq:obj} maximizes the smallest margin by which the accuracy $a_u$ of a UE (the F1 score against the most expensive configuration) exceeds its requirement $A_u$.
Accuracy is in the objective, not a constraint (G3), because the runtime estimate can be wrong and a larger margin absorbs the error.
Eq.~\eqref{eq:c_lat} requires the 95th percentile of the E2E latency $l_u$ to be within $L_u$ (G2).
Eq.~\eqref{eq:c_miss} keeps the ratio of UL slots with an L1 deadline miss over the whole run at most $\epsilon$ (0.2\%; \S\ref{sec:motiv:setup}), since misses are too rare to measure in a short interval (G1).
Eq.~\eqref{eq:c_sm} limits the SMs to the $N_{\mathrm{SM}}$ of the GPU.

\hspace{-0.4cm}
\textbf{Challenges and key ideas.}
\label{sec:design:challenges}
\label{sec:design:ideas}
This problem is hard to solve directly because of three challenges.
\sysname{} answers each with one key idea, and all three build on a single value, the slot TB bound $B$.

\begin{itemize} [leftmargin=*, nosep]
\item \textbf{C1: Coupling.}
GPU partitioning, AI configuration, and radio resources are coupled through memory bandwidth and the slot TB (O1, O2), and the decision for one UE also changes the latency of the others.
\textbf{K1: Predict the couplings.}
Therefore, \sysname{} predicts L1 deadline misses with two offline profiles linked by memory bandwidth, and the latency of all UEs with a simulation of the UL and inference queues (\S\ref{sec:planner:profiles}, \S\ref{sec:planner:decision}).
\item \textbf{C2: Time scales.}
GPU partitioning and AI configuration change slowly (O3; e.g., a new bitrate needs a new keyframe), whereas radio resources change in every slot.
\textbf{K2: Split the time scales with $B$.} Therefore, the planner decides the slow knobs and $B$, $\mathbf{x}(t) = (\{c_u(t)\}, \{S_k(t)\}, S_R(t), B(t))$, every second, and the MAC scheduler decides the grants $g_u[n]$ in every slot while keeping the slot TB within $B$ (\S\ref{sec:planner}, \S\ref{sec:mac}).
\item \textbf{C3: Runtime search.}
One decision has up to $3 \times 10^{9}$ candidates (4 UEs, 2 AI tasks, 36 configurations, 44 SMs), and accuracy is unknown and scene-dependent at runtime.
\textbf{K3: Search greedily and calibrate online.} Therefore, \sysname{} greedily evaluates only candidates near the previous decision, and corrects the accuracy table of each UE with runtime measurements (\S\ref{sec:planner:search}).
\end{itemize}

\hspace{-0.4cm}
\textbf{How the bound works.}
For each candidate decision, the planner reads the memory bandwidth of AI inference from the first profile.
It then finds in the second profile the largest slot TB whose L1 deadline miss ratio stays within $\epsilon$ at that bandwidth and number of L1 SMs, i.e., the slot TB capacity, and it sets the slot TB bound $B$ to this value.
In every slot, the MAC scheduler keeps the actual slot TB, $\mathrm{TB}[n]$, within $B$.
Uplink data beyond $B$ waits in the transmit queue of the UE.
The wait adds latency, but it prevents an L1 deadline miss that would drop the uplink of every UE in that slot, and the planner includes the wait in its latency simulation.

\subsection{System Architecture}
\label{sec:design:arch}

\begin{figure}[t]
    \setlength{\abovecaptionskip}{2pt}
    \centering
    \includegraphics[width=\linewidth]{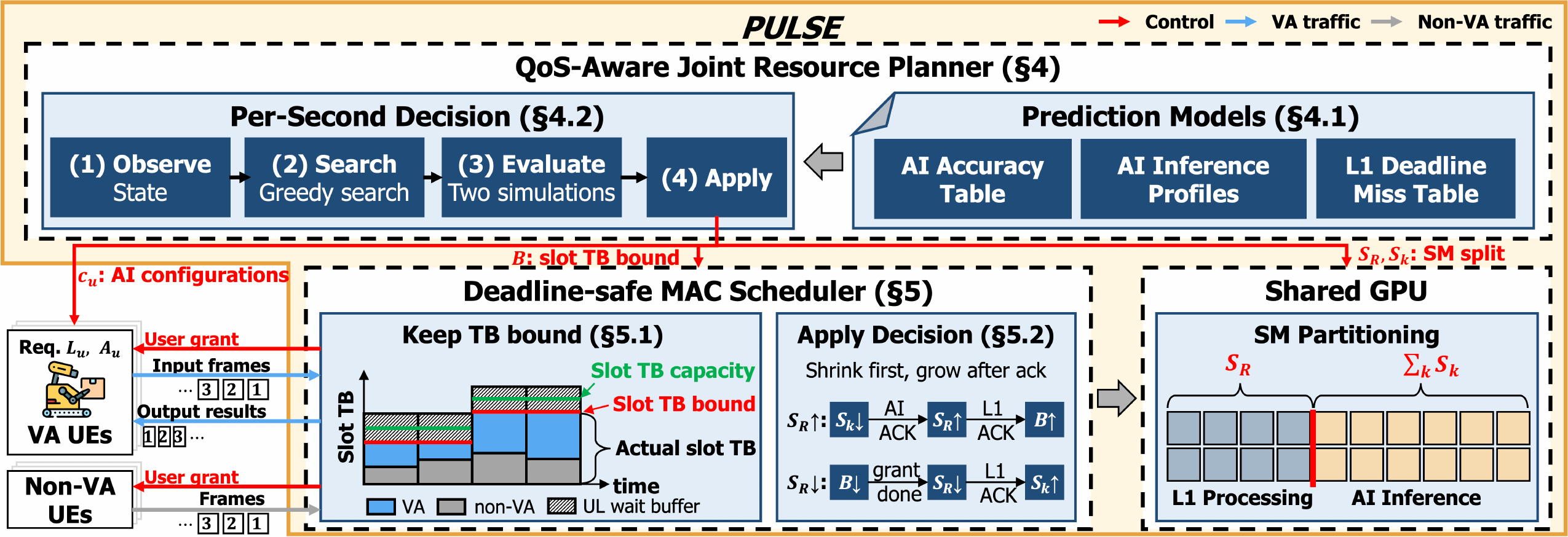}
    \caption{Overview of \sysname{}. The planner decides the AI configuration, the GPU partitioning, and the slot TB bound $B$ every second (K1, K3), and the MAC scheduler keeps the actual slot TB within $B$ in every slot (K2).}
    \label{fig:sys_overview}
    \Description{}
    \vspace{-0.5\baselineskip}
\end{figure}

Fig.~\ref{fig:sys_overview} shows \sysname{} built on K1--K3.
On one GPU, L1 processing handles the uplink of all UEs, and AI inference processes the video of the VA UEs.
Two components handle the two time scales of K2.

\begin{itemize} [leftmargin=*, nosep]
    \item The \textbf{QoS-aware joint resource planner} (\S\ref{sec:planner}) makes decisions every second. Its inputs are the offline profiles (K1, K3) and the observations of the last second (L1 deadline miss records, frame arrivals at the AI inference queue, accuracy measurements, and per-UE reports from the gNB MAC). It estimates the accuracy of each UE (K3), generates AI configuration candidates by greedy search, sets the GPU partitioning and $B$ for each candidate, and predicts the latency of all UEs (K1). It selects the decision $\mathbf{x}(t)$ that maximizes the minimum per-UE accuracy margin, and sends $c_u$ to the UEs and AI inference, $S_k$ and $S_R$ to the GPU, and $B$ to the MAC scheduler.
    \item The \textbf{deadline-safe MAC scheduler} (\S\ref{sec:mac}) makes decisions in every slot. It allocates PRBs and MCS so that the data in the slot do not exceed $B$ (K2), and it applies $B$ and $S_R$ together so that they stay consistent when the planner changes its decision. L1 processing records every L1 deadline miss, which the planner uses in its next decision.
\end{itemize}
The scheduler holds only one value, $B$, so it does not need the state of AI inference, and the planner does not need to predict the load of each slot.
The next two sections describe the two components.

\section{QoS-Aware Joint Resource Planner}
\label{sec:planner}
 
This section describes the design of the QoS-aware joint resource planner (planner).
Every second, the planner decides $\mathbf{x}(t)$: the AI configuration $c_u$ of each UE, the SMs $S_k$ of each AI task and $S_R$ of L1 processing, and the slot TB bound $B$ (K2, \S\ref{sec:design:ideas}).
First, we describe the models that predict the accuracy, the AI memory bandwidth, and the L1 deadline miss of a decision (Table~\ref{tab:planner_models}; K1, \S\ref{sec:planner:profiles}).
Then, we describe how the planner searches for the best decision (K3, \S\ref{sec:planner:decision}).

\subsection{Prediction Models}
\label{sec:planner:profiles}
\label{sec:planner:predict}

\begin{table}[H]
    \setlength{\abovecaptionskip}{2pt}
    \vspace{-0.5\baselineskip}
    \caption{Prediction models of the planner.}
    \label{tab:planner_models}
    \footnotesize
    \setlength{\tabcolsep}{2.5pt}
    \renewcommand{\arraystretch}{1.25}
    \setlength{\aboverulesep}{0pt}
    \setlength{\belowrulesep}{0pt}
    \newcommand{\tabeq}[1]{\refstepcounter{equation}\label{#1}(\theequation)}
    \begin{tabular}{@{}>{\raggedright\arraybackslash}m{0.155\linewidth}>{\centering\arraybackslash}m{0.14\linewidth}>{\centering\arraybackslash}m{0.18\linewidth}>{\centering\arraybackslash}m{0.41\linewidth}>{\raggedleft\arraybackslash}m{0.03\linewidth}@{}}
        \toprule
        Metric & Offline profile & Runtime input & Model & \\
        \midrule
        \textbf{Accuracy} $\hat{a}_u$
            & $a^{\mathrm{tab}}(c)$
            & $a_u^{\mathrm{meas}}(c)$
            & $\hat{a}_u(c) = a^{\mathrm{tab}}(c) + \mu_u + \alpha_u(c) + \beta_u(c) + \gamma_u(c)$
            & \tabeq{eq:acc_est} \\
        \textbf{AI mem.\ BW} $b$
            & $f_k(b \mid c, \mathrm{bs}, S_k)$\par per 3\,ms
            & busy share $\rho_k$
            & $b = \sum_k b_k$, \; $b_k \sim (1-\rho_k)\,\delta_0 + \rho_k f_k$
            & \tabeq{eq:mbw} \\
        \textbf{L1 miss} $\hat{p}$
            & $m(z; S_R, b)$
            & $\Pr[b]$
            & $\hat{p} = \sum_b \Pr[b]\, m(B; S_R, b)$
            & \tabeq{eq:p_hat} \\
        \textbf{Miss target} $\epsilon_{\mathrm{now}}$
            & --
            & $N$ UL slots, $K$ misses
            & $\epsilon_{\mathrm{now}} = \mathrm{clip}\big(\epsilon + \tfrac{\epsilon N - K}{n_{\mathrm{UL}} T},\, 0.1\epsilon,\, 3\epsilon\big)$
            & \tabeq{eq:eps_now} \\
        \textbf{Slot TB bound} $B$
            & --
            & $\hat{p}$, $\epsilon_{\mathrm{now}}$
            & $B = \max\{B : \hat{p} \le \epsilon_{\mathrm{now}}\}$
            & \tabeq{eq:B_sel} \\
        \bottomrule
    \end{tabular}
    \vspace{-0.5\baselineskip}
\end{table}

\textbf{Offline accuracy table and online calibration.}
\emph{The planner calibrates the accuracy table for each UE online with a few measurements (K3)}: the offline table $a^{\mathrm{tab}}(c)$ holds the accuracy of every AI configuration (4 models $\times$ 3 input sizes $\times$ 3 bitrates), but the effect of each knob on accuracy depends on the scene of the UE~\cite{yi2026pendulum}.
It measures all 12 pairs of model and input size when a UE joins, and then 3 configurations every 10 seconds in round-robin order (all 36 within 120 seconds).
For each measurement, the UE sends the same scene at the needed bitrates, and the inference server computes the F1 score $a_u^{\mathrm{meas}}(c)$ against the most expensive configuration (\S\ref{sec:motiv:setup}).

\emph{The planner models the accuracy of UE $u$ as the table value plus a correction (Eq. \eqref{eq:acc_est}), which has two parts}:
(1) $\mu_u$ represents how much easier or harder the scene of the UE is than the videos of the table, and it shifts the accuracy of all configurations by the same amount.
(2) $\alpha_u(c)$, $\beta_u(c)$, and $\gamma_u(c)$ represent how much more or less the model, input size, and bitrate help in this scene than in the table (e.g., a larger input helps more in a scene with many small objects).
The planner fits these terms to the UE's measurements with least squares.
Until enough measurements arrive, it keeps the second part small, adjusting only $\mu_u$ first.

\hspace{-0.4cm}
\textbf{AI inference latency and memory bandwidth.}
The AI inference profile (the first profile of K1) holds how the latency and memory bandwidth of AI inference change with the AI configuration and the number of SMs allocated to AI, measured when AI inference runs alone (Figs.~\ref{fig:motiv_membw} and ~\ref{fig:sm_alloc_problem}d).
An L1 deadline miss occurs when AI inference contends with PUSCH processing for memory bandwidth, and it depends on how heavy the contention is and how long it lasts during PUSCH processing (O1).
\emph{Hence, the profile measures the distribution $f_k$ of memory bandwidth in 3~ms windows, instead of the mean over a batch, where each window covers the PUSCH processing of one UL slot.}
At runtime, the AI queue simulation (\S\ref{sec:planner:evaluate}) gives the busy share $\rho_k$ of each AI task $k$, i.e., the fraction of time that the task runs inference.
The memory bandwidth $b$ is then the sum over the AI tasks, where each task adds zero when idle and a sample of $f_k$ when busy (Eq. \eqref{eq:mbw}).

\hspace{-0.4cm}
\textbf{L1 deadline miss and slot TB bound.}
The L1 deadline miss table (the second profile of K1) gives the miss ratio $m(z; S_R, b)$ of a UL slot whose slot TB is $z$ when L1 processing has $S_R$ SMs and AI inference uses the memory bandwidth $b$ during the PUSCH processing of the slot.
To build it, we run L1 processing next to YOLO and ResNet inference \cite{he2016resnet} with various configurations and SMs, so that PUSCH processing meets memory contention of different strengths and lengths.
For every UL slot, we record $S_R$, the actual slot TB, whether the slot missed the L1 deadline, and how much AI inference used memory bandwidth while it overlapped with the PUSCH processing of the slot (measured with GPU performance counters).
As a result, the table describes how L1 processing reacts to memory contention, not to a particular AI model (O1).

\emph{With this table, the planner sets the slot TB bound $B$ (K2) to the largest slot TB whose miss ratio $\hat{p}$, averaged over the distribution of $b$, stays within $\epsilon_{\mathrm{now}}$ (Eqs. \eqref{eq:p_hat}, \eqref{eq:B_sel})}, i.e., its estimate of the slot TB capacity (Fig.~\ref{fig:motiv_ran_sm}d).
However, even with the same mean bandwidth, the bursts of AI memory traffic overlap with L1 processing differently each time, so the actual miss ratio can differ from the table.
\emph{To absorb this gap, instead of $\epsilon$ in Eq. \eqref{eq:c_miss}, the planner uses the miss target $\epsilon_{\mathrm{now}}$}, which it updates in every decision with the misses that L1 records (\S\ref{sec:mac:count}; Eq. \eqref{eq:eps_now}).
If $K$ of the $N$ UL slots so far missed the L1 deadline, $\epsilon N - K$ is the room left below $\epsilon$ (negative if over).
The planner spreads this room over the $n_{\mathrm{UL}} T$ UL slots of the next $T$ seconds ($T = 30$).
The clip keeps the target above zero when misses cluster, and it stops room saved over a long time from being used up at once.

\subsection{Per-Second Decision}
\label{sec:planner:decision}
\label{sec:planner:search}

\begin{wrapfigure}{r}{0.4\linewidth}
    \vspace{-1\baselineskip}
    \setlength{\abovecaptionskip}{2pt}
    \centering
    \includegraphics[width=\linewidth]{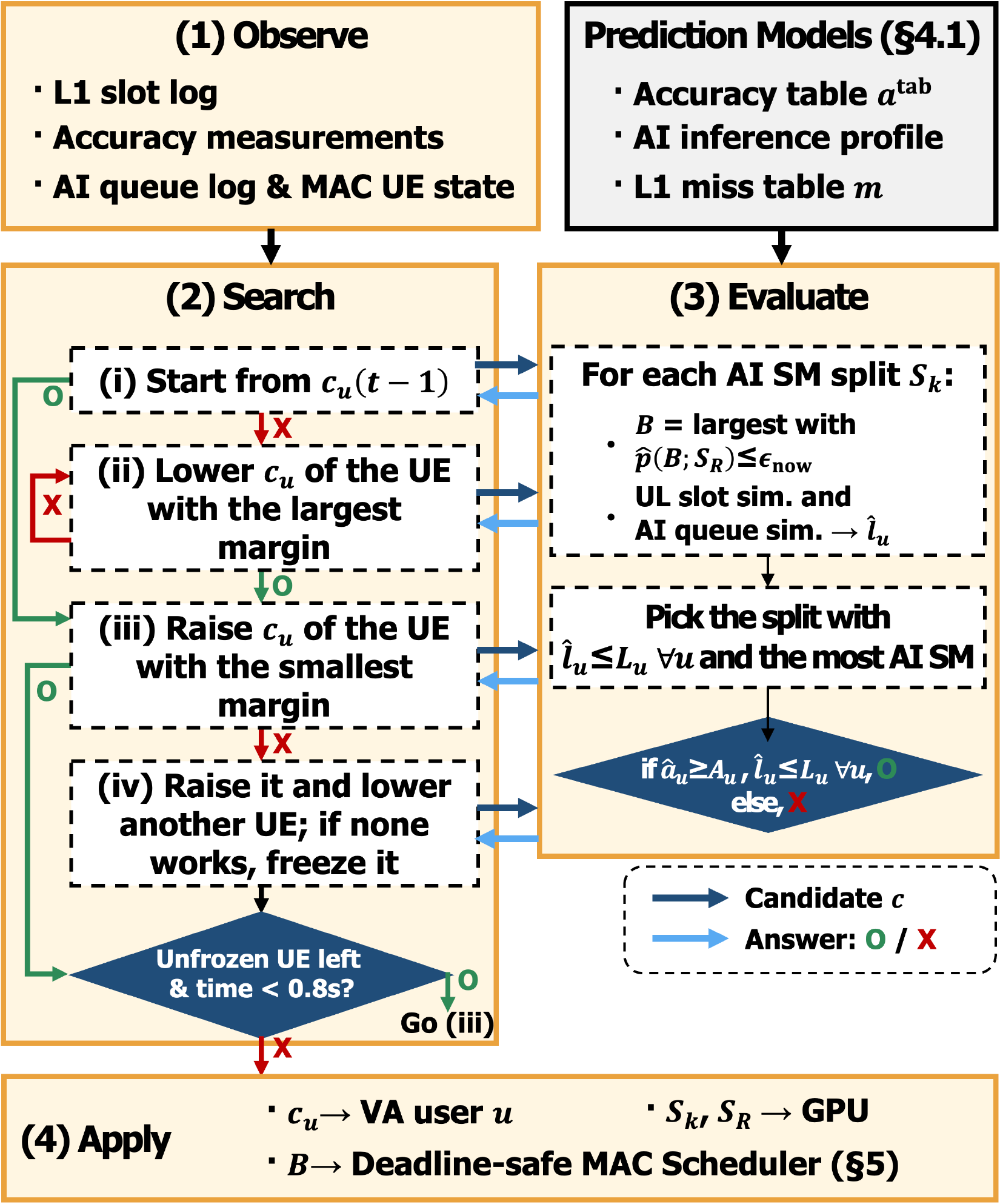}
    \caption{Workflow of the planner.}
    \label{fig:sys_workflow}
    \Description{}
    \vspace{-1\baselineskip}
\end{wrapfigure}

Each decision of the planner has four steps: Observe, Search, Evaluate, and Apply (Fig.~\ref{fig:sys_workflow}).

\hspace{-0.4cm}
\textbf{Observe.}
The planner collects the records of the last second: the AI queue records (the queue arrival time of each frame and its uplink and decoding time), the new accuracy measurements, the UL slot records of L1 (\S\ref{sec:mac:count}), and the per-UE state that the gNB MAC scheduler already tracks for all UEs, including non-VA UEs (MCS, received bytes, buffer status, and power headroom\footnote{The OAI gNB limits the PRBs that a UE gets in a slot by its power headroom, and the planner uses the same limit in its uplink slot simulation.}).
With them, it updates $\hat{a}_u$ and $\epsilon_{\mathrm{now}}$, which stay fixed within the decision.

\hspace{-0.4cm}
\textbf{Search.}
The number of configuration combinations grows exponentially with the number of UEs (C3, \S\ref{sec:design:challenges}), so the planner cannot try them all.
Instead, it starts from the previous decision $\mathbf{x}(t-1)$ and changes the configuration of one UE by one step at a time.

\textit{One step.}
A lower bitrate shortens the uplink delay and lowers the slot TB, and a shorter GPU time needs fewer AI SMs and shortens the queue wait.
Hence, if a configuration $c'$ has the same or higher $\hat{a}_u$ and the same or lower bitrate and GPU time than $c$, the planner never needs $c$.
It removes such configurations and sorts the rest (the Pareto set) in one line in order of the accuracy estimate $\hat{a}_u$.
One step moves a UE up or down this line.
Since $\hat{a}_u$ differs by UE \eqref{eq:acc_est}, the line also differs by UE.

\textit{Search order.}
If the previous decision violates a constraint under the new observation, the planner first lowers UEs, starting from the one with the largest margin $\hat{a}_u - A_u$ in \eqref{eq:obj}, until the constraints hold.
It then raises the UE with the smallest margin one step at a time, following \eqref{eq:obj}.
If there is no room, it tries to make room by lowering a UE with a large margin.
If this also fails, it does not raise that UE further in this decision.
It repeats this until no UE can be raised or 0.8 seconds pass, which leaves time for \textbf{Observe} and \textbf{Apply}.
If even the lightest configurations that meet the accuracy requirements violate a constraint, the planner also goes below the requirements and chooses the decision with the smallest weighted sum of violations, following the priority of goals in \S\ref{sec:design:goals}.
Algorithm~\ref{alg:search} in Appendix~\ref{app:search} gives the full procedure.

\hspace{-0.4cm}
\textbf{Evaluate.}
\label{sec:planner:evaluate}
{\bf Search} changes only the AI configurations, and {\bf Evaluate} chooses the GPU partitioning and $B$ for each candidate $\{c_u\}$.
For this, it tries the SM splits of the AI tasks ($S_R$ takes the remaining SMs) and, for each split, runs two simulations on the records of the last 10 seconds.
\begin{itemize}[leftmargin=*, nosep]
    \item \emph{AI queue simulation.} It replays the actual queue arrival times of the frames with the $\{c_u\}$ and $S_k$ of the candidate. It gives the queueing delay and inference latency of each frame, and the busy share $\rho_k$ of each AI task for \eqref{eq:mbw}.
    \item \emph{Uplink slot simulation.} VA UEs send frames at the bitrate of $c_u$, and non-VA UEs send at their measured rates, both starting from their reported buffers. With the recent MCS and the PRB limit from the power headroom, it simulates how the scheduler (\S\ref{sec:mac}) divides the PRBs under $B$ in every UL slot, and it gives the uplink delay of each frame.
\end{itemize}
Both simulations also include the upload and inference of the accuracy measurement clips.
The planner obtains $B$ from $\rho_k$ (\S\ref{sec:planner:profiles}).
If even the smallest $B$ cannot keep $\hat{p}$ within $\epsilon_{\mathrm{now}}$, the planner drops this SM split.
Otherwise, it shifts the queue arrivals by the change in uplink delay under $B$ and runs the AI queue simulation again.
The frame E2E latency is the sum of the uplink delay, decoding, queueing, inference, and downlink (5~ms), and $\hat{l}_u$ is its 95th percentile \eqref{eq:c_lat}.
The planner corrects this prediction with the ratio of the actual to the predicted number of frames that missed the latency requirement or were dropped in the last 60 seconds.
A frame whose uplink delay leaves less than 50~ms before the latency requirement counts as late before inference, so the planner leaves it out of the AI queue simulation and this ratio.
Among the SM splits in which every $\hat{l}_u$ meets its requirement and the load of each AI task is at most 85\% (near full load, a small simulation error changes the queue wait a lot), the planner chooses the one that gives AI the most SMs.

\hspace{-0.4cm}
\textbf{Apply.}
The planner applies the chosen decision right away: $S_k$ and $S_R$ go to the GPU, $B$ goes to the scheduler, and $c_u$ goes to the UEs and the AI inference (\S\ref{sec:mac:apply} gives the order).

\section{Deadline-Safe MAC Scheduler}
\label{sec:mac}

The deadline-safe MAC scheduler (scheduler) enforces the decision of the planner in every slot.
It keeps the slot TB within $B$ (\S\ref{sec:mac:budget}), and it applies a new decision without breaking this bound (\S\ref{sec:mac:apply}).

\subsection{Keeping the Slot TB Bound}
\label{sec:mac:budget}

\textbf{Granting within the bound.}
In every UL slot, the scheduler assigns PRBs to the UEs in order within the remaining bound, so that the sum of their TBs does not exceed $B$.
Once the bound is used up, the other UEs get no grant in that slot, and their data wait in their UL buffers for a later UL slot.
Other than the bound, the scheduler keeps the existing UL scheduling as it is (e.g., proportional fair order, MCS, and layers).

\hspace{-0.4cm}
\textbf{Handling retransmissions.}
A HARQ retransmission must resend the failed TB as it is, and the existing scheduler gives no new grant to the UE until it is sent.
Thus, the scheduler gives the bound of each UL slot to retransmissions first.
However, right after $B$ shrinks, a retransmission of a TB sent under the previous $B$ can be larger than the new $B$, and the uplink of the UE would stall until $B$ grows again.
In this case only, the scheduler sends this retransmission alone in the next UL slot and exceeds $B$.
Even if this slot misses the L1 deadline, only this UE is affected, which costs less than the stall.

\hspace{-0.4cm}
\textbf{Recording L1 deadline misses.}
\label{sec:mac:count}
In every UL slot, L1 logs when it delivers the result to L2.
At each decision, the planner counts the UL slots of the last second and those whose result came after the L1 deadline (2~ms after the slot start), and it adds them to $N$ and $K$ of \eqref{eq:eps_now}.

\subsection{Applying the Decision}
\label{sec:mac:apply}

\begin{wrapfigure}{r}{0.4\linewidth}
    \vspace{-0.5\baselineskip}
    \setlength{\abovecaptionskip}{2pt}
    \centering
    \includegraphics[width=\linewidth]{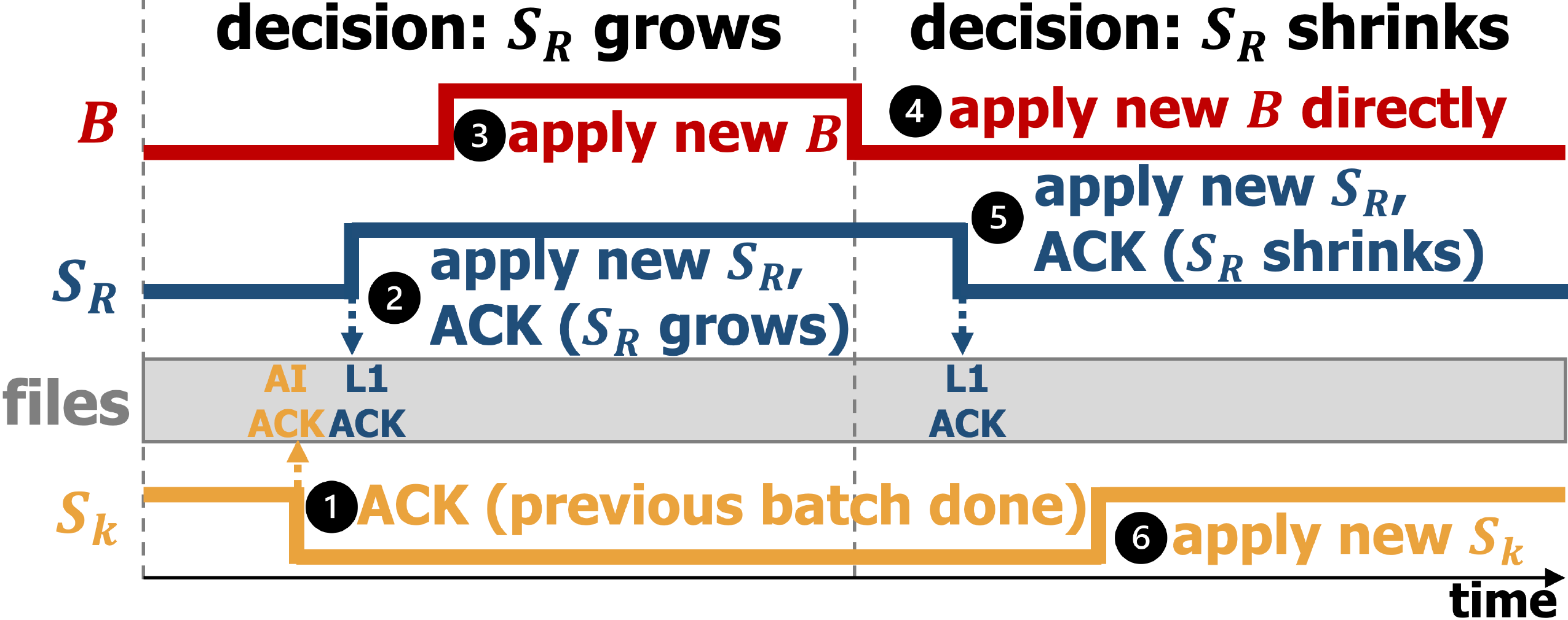}
    \caption{Decision update order.}
    \label{fig:mac_apply}
    \Description{}
    \vspace{-0.5\baselineskip}
\end{wrapfigure}

\textbf{Why the order matters.}
The planner writes $S_R$ to a small control file, which L1 reads in every UL slot to run L1 processing in a green context of that size.
AI inference uses a green context of the new $S_k$ from its next batch, and $B$ goes to the scheduler.
However, the new $S_R$, $S_k$, and $B$ cannot take effect at the same time, for two reasons.
First, an SM can move between L1 and AI inference only after the work on it finishes, and an AI batch takes much longer than a UL slot.
Second, the new $B$ is set for the new $S_R$ \eqref{eq:B_sel}.
If the two take effect in the wrong order, the slot TB can exceed the slot TB capacity that the L1 deadline miss table gives for the current $S_R$ and $b$ (\S\ref{sec:planner:profiles}), and L1 deadline misses can rise.
This happens if the new $B$ is larger than the previous one and takes effect before $S_R$ grows, or if $S_R$ shrinks while grants under the previous, larger $B$ remain.

\hspace{-0.4cm}
\textbf{Shrink first, grow after an ACK.}
The planner changes the shrinking side first and the growing side only after an ACK confirms the first change (Fig.~\ref{fig:mac_apply}).
Each AI task sends an ACK when its batch on the previous SMs is done.
L1 sends an ACK when it processes UL slots with the new $S_R$ and has delivered the last result under the previous $S_R$ to L2.
When $S_R$ grows (steps 1--3), the AI SMs shrink first, $S_R$ grows after the AI ACKs, and $B$ grows after the L1 ACK.
When $S_R$ shrinks (steps 4--6), $B$ shrinks first, $S_R$ shrinks once the grants under the previous $B$ have passed L1 (a few ms), and $S_k$ grows after the L1 ACK.
If an ACK does not arrive in time, the planner keeps the previous value of the growing side for this decision.

\section{Implementation}
\label{sec:implementation}

\afterpage{
\begin{figure}[t]
    \setlength{\abovecaptionskip}{2pt}
    \centering
    \includegraphics[width=\linewidth]{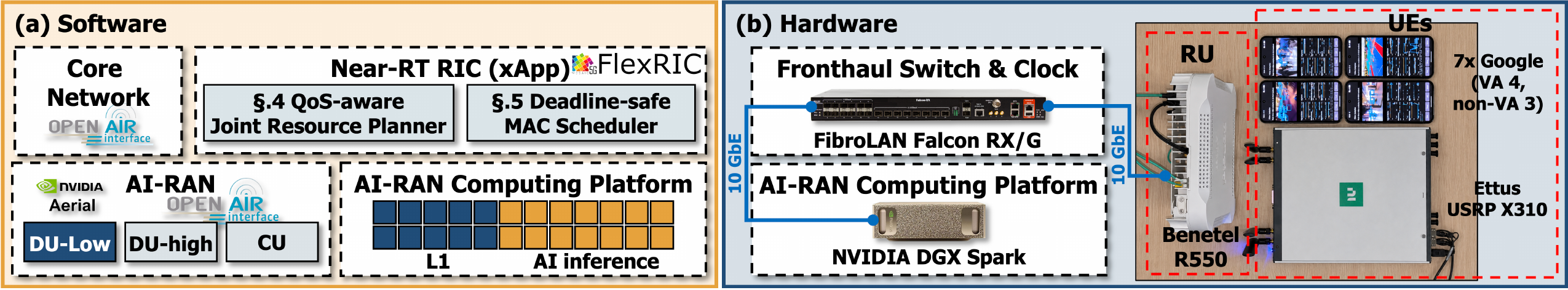}
    \caption{AI-RAN testbed: L1 processing and AI inference share one DGX Spark GPU. }
    \label{fig:AI-RAN_tetbed}
    \Description{}
    \vspace{-0.5\baselineskip}
\end{figure}
}

This section describes our AI-RAN testbed (Fig.~\ref{fig:AI-RAN_tetbed}) and how we implement \sysname{} on it.

\hspace{-0.4cm}
\textbf{Testbed.}
One NVIDIA DGX Spark is the AI-RAN node, and it runs L1 processing and AI inference together on the same GPU (Fig.~\ref{fig:AI-RAN_tetbed}).
NVIDIA Aerial 26-1~\cite{nvidia2026aerial} runs L1 processing on its GPU, and OpenAirInterface (OAI)~\cite{kaltenberger2020oai} (L2/L3 and the 5G core) and FlexRIC~\cite{schmidt2021flexric} (near-RT RIC) run on its CPU.
The Spark connects to a Benetel RAN550 RU over the O-RAN 7.2x fronthaul (10\,GbE), and a FibroLAN Falcon RX/G serves as the fronthaul switch and the GNSS-based PTP grandmaster.
The cell uses 100\,MHz (273 PRBs), 30\,kHz subcarrier spacing, and the TDD pattern DDDDDDDSUU.
Seven commercial smartphones connect to it: four VA UEs (Google Pixel 10) and three non-VA UEs (Google Pixel 10, 10a, and 9 Pro XL) that keep sending 1080p video (4\,Mbps, 30\,fps) to an external server.
On the downlink, an OAI nrUE on a USRP X310 receives a constant load.
 
\hspace{-0.4cm}
\textbf{\sysname{} implementation.}
All components of \sysname{} run on the Spark and use O-RAN components and interfaces.
The planner is a Python xApp on FlexRIC.
Every second, it reads the UL slot records of L1, the AI inference queue records, and the per-UE state of the gNB MAC, and it sends its decision over E2 with E2SM-RC control messages: the gNB receives $B$ and $S_R$, and an E2 node attached to the AI inference process receives $c_u$ and $S_k$.

The scheduler is the UL scheduler of OAI with the slot TB bound (\S\ref{sec:mac}), and our modified cuphydriver of Aerial runs PUSCH in a CUDA green context of $S_R$ SMs in every slot.
The AI inference process takes the video from the SDAP of the gNB (local breakout), decodes it with NVDEC\footnote{NVDEC is a hardware engine separate from the SMs, so decoding does not take SMs from L1 processing or AI inference.}, and runs YOLO26 and ResNet-18 in batches, each AI task in a green context of $S_k$ SMs.
A batch holds up to 4 frames of the same model and input size, starting from the frame with the least time left until its latency requirement, and the process drops a frame that can no longer meet its requirement.

L1 and the AI inference process create a green context for each SM count in advance and switch between them, so a new $S_R$ or $S_k$ does not create a context at runtime.
The UE app encodes the dataset video with the H.264 encoder of the phone (10\,fps, 1\,s GoP) at the given bitrate, sends it over UDP, and measures the E2E latency of each frame from the returned result.
For an accuracy measurement, it encodes the frame to measure together with the five frames before it at each requested bitrate, so that the measured frame is not a keyframe, and the server scores only that frame.
We used an AI coding agent to help write parts of this implementation.
\section{Evaluation}
\label{sec:evaluations}

We evaluate \sysname{} on our testbed (\S\ref{sec:implementation}) against VA methods designed for MEC, alone and combined with AI-RAN GPU partitioning, in static (\S\ref{sec:evaluation:static}) and dynamic (\S\ref{sec:evaluation:dynamic}) networks.
We then compare it with MEC (\S\ref{sec:evaluation:mec}) and examine its design (\S\ref{sec:evaluation:microbenchmark}).

\subsection{Experimental Setup}
\label{sec:evaluation:setup}

\textbf{Workload and scenario.}
To use videos similar to those that robots capture in factories, the VA UEs send the test videos of SiT~\cite{bae2023sit}, recorded by the front camera of a robot driving among pedestrians, and the accuracy table uses its train videos.
Task A detects people with YOLO26, and Task B also classifies each person as standing or sitting with ResNet-18.
Following the time that a robot takes from observation to action~\cite{geminirobotics2025}, both tasks require an E2E latency of 250\,ms.
Each UE has 36 AI configurations (4 models $\times$ 3 input sizes $\times$ 3 bitrates).
A 600\,s run has four phases, each with a different load on L1 processing and AI inference (Fig.~\ref{fig:eval_timeline}): (1) \emph{AI load}, two Task A UEs require an accuracy of 0.92; (2) \emph{UL load}, the requirement drops to 0.90, which lowers the AI load, and the non-VA UEs send at 8\,Mbps and 60\,fps, which raises the L1 load; (3) \emph{Both}, two Task B UEs (0.85) join and the non-VA UEs return to 4\,Mbps; and (4) \emph{Light}, one Task A and one Task B UE leave.
In the \emph{static} network, the phones stay in front of the RU.
In the \emph{dynamic} network, the gNB replays the power headroom of each UE, recorded while people carried the phones around our lab.

\hspace{-0.4cm}
\textbf{Baselines.}
We use three VA methods designed for MEC: ARMA~\cite{yi2025arma}, Pendulum~\cite{yi2026pendulum}, and SMEC~\cite{zhang2026smec}.
All baselines run on our testbed, sharing one DGX Spark GPU between L1 processing and AI inference.
The VA methods choose the AI configuration of each UE.
Alone (\emph{X w/o}), each gives L1 processing 40 SMs for its worst case next to AI inference (Fig.~\ref{fig:motiv_ran_sm}) and AI inference the other 8.
We also combine each with an AI-RAN GPU sharing method, WEAVER~\cite{xue2026weaver} or our implementation of Beaver*~\cite{yao2026beaver} (\emph{X w/ WEAVER}, \emph{X w/ Beaver*}), which chooses the SMs of L1 processing from a table measured with L1 processing alone.
Beaver* also holds each AI kernel at launch while L1 runs PUSCH processing (Appendix~\ref{app:beaver}).
SMEC keeps the AI configuration that the application sets, without changing it at runtime.
We set it to the most accurate configuration that processes the peak load within the latency requirement on the AI SMs (Task A s960 and Task B m640 for SMEC w/o, and m1280 and m960 with WEAVER or Beaver*, all at 2\,Mbps).
This favors SMEC, as we chose it knowing the peak load and the AI SMs in advance.

\hspace{-0.4cm}
\textbf{Metrics.}
(1) \emph{p95 E2E latency}: the 95th percentile of the E2E latency of the VA frames.
(2) \emph{Accuracy requirement satisfaction}: the fraction of frames whose accuracy (F1 score) meets the requirement. As in streaming accuracy~\cite{li2020streaming}, we score a dropped or late frame with the latest result that the UE holds at that time.
(3) \emph{Admission}: the fraction of frames that AI inference processes without dropping them.
(4) \emph{L1 deadline miss}: the fraction of UL slots that miss the L1 deadline ($\epsilon = 0.2\%$ for \sysname{}).

\hspace{-0.4cm}
\textbf{Summary.} The highlights of our evaluation are as follows:
\begin{itemize} [leftmargin=*, nosep]
    \item \sysname{} kept the L1 deadline miss ratio at 0.17\% in both the static and dynamic networks, 96--99\% below that of the VA methods combined with AI-RAN GPU sharing, and raised accuracy requirement satisfaction by up to 32\,pp over \emph{X w/o} (\S\ref{sec:evaluation:static}, \S\ref{sec:evaluation:dynamic}).
    \item On one shared AI-RAN GPU, \sysname{} reached a satisfaction similar to that of ARMA and Pendulum on a dedicated MEC server with only about 40\% of their GPU power (\S\ref{sec:evaluation:mec}).
    \item The slot TB bound is what keeps the per-second SM split safe: without its enforcement at the MAC scheduler, the misses rose to about five times $\epsilon$, and the greedy search reached the optimal objective in 81\% of the decisions within 0.8\,s (\S\ref{sec:evaluation:microbenchmark}).
\end{itemize}

\subsection{Performance under Static Network}
\label{sec:evaluation:static}

\begin{figure}[t]
    \setlength{\abovecaptionskip}{2pt}
    \centering
    \includegraphics[width=\linewidth]{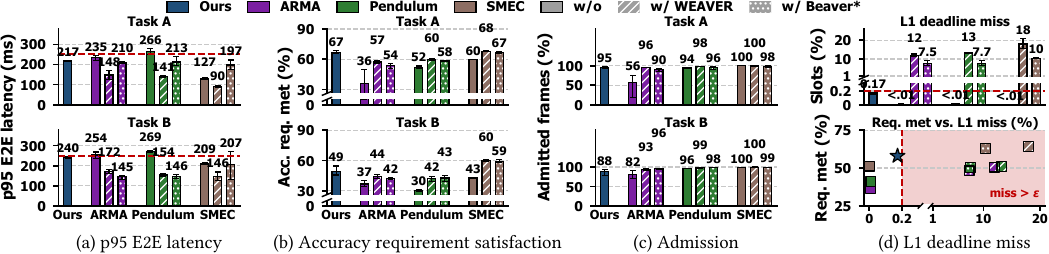}
    \caption{Performance under the static network (mean of three runs; line: min--max).}
    \label{fig:eval_static}
    \Description{}
    \vspace{-0.5\baselineskip}
\end{figure}

\begin{wrapfigure}{r}{0.3\linewidth}
    \vspace{-0.5\baselineskip}
    \setlength{\abovecaptionskip}{2pt}
    \centering
    \includegraphics[width=\linewidth]{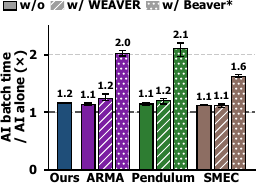}
    \caption{AI slowdown.}
    \label{fig:app_ai_slowdown}
    \Description{}
    \vspace{-1\baselineskip}
\end{wrapfigure}

In the static network, the uplink channel of each UE stays stable, so the methods differ only in how they handle the load changes of the four phases.
Only \sysname{} kept the L1 deadline miss ratio within $\epsilon$ while giving AI inference enough SMs (Fig.~\ref{fig:eval_static}), and three findings explain why.

\textbf{(1) Static worst-case SMs starve AI inference.}
\emph{X w/o} sizes L1 processing for its worst case, so it almost never missed the L1 deadline (at most 0.009\%).
However, most of these 40 SMs stay idle, since L1 processing alone used only 2.1 of 40 SMs on average (Fig.~\ref{fig:sm_alloc_problem}a).
AI inference ran on only the remaining 8 SMs, on which a YOLO26x batch alone takes 647~ms, far beyond the 250~ms requirement (Fig.~\ref{fig:sm_alloc_problem}d), so it could not use heavier AI configurations.
Hence, its satisfaction stayed at 36--60\% for Task A and 30--43\% for Task B.

\textbf{(2) GPU sharing without the slot TB misses the L1 deadline.}
\emph{X w/ WEAVER} and \emph{X w/ Beaver*} give L1 processing the SMs that the UL traffic needs when L1 processing runs alone (about 9--10; Fig.~\ref{fig:motiv_ran_sm}).
AI inference therefore ran on about 38--39 SMs, and the satisfaction rose by up to 21\,pp over \emph{X w/o}.
However, the table ignores the memory bandwidth of AI inference (O1), so 12--18\% (WEAVER) and 7.5--10\% (Beaver*) of UL slots missed the L1 deadline, about 40--90 times $\epsilon$.
Beaver* lowered the misses by holding AI kernels, but this made one AI batch 1.6--2.1 times as long as with AI inference alone, whereas it was 1.1--1.2 times with the other methods (Fig.~\ref{fig:app_ai_slowdown}; O3).
Hence, its satisfaction was not higher than that of \emph{X w/ WEAVER}.

\begin{wrapfigure}{r}{0.4\linewidth}
    \setlength{\abovecaptionskip}{2pt}
    \centering
    \includegraphics[width=\linewidth]{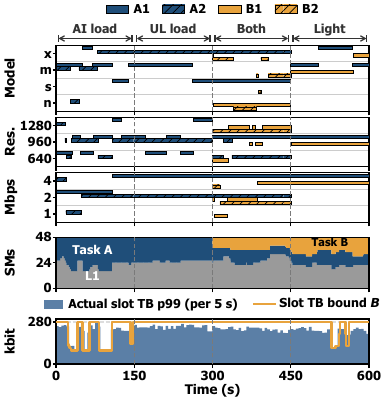}
    \caption{Decisions of \sysname{} over time.}
    \label{fig:eval_timeline}
    \Description{}
    \vspace{-0.5\baselineskip}
\end{wrapfigure}
\textbf{(3) \sysname{} meets the L1 deadline with far more AI SMs.}
\sysname{} moves SMs between L1 processing and AI inference and changes $B$ every second with the load (Fig.~\ref{fig:eval_timeline}).
In the {\em AI load} phase, it gave AI inference more SMs (21 L1 SMs on average) and lowered $B$ instead in 45\% of the decisions.
In the {\em UL load} and {\em Both} phases, it gave L1 processing more SMs (25 and 27) and rarely lowered $B$, which would delay the uplink.
As a result, AI inference ran on 25.5 SMs on average, three times as many as in \emph{X w/o}, and the L1 deadline miss ratio stayed at 0.17\%.
The satisfaction (66.6\% for Task A and 49.4\% for Task B) was the highest among the methods within $\epsilon$, up to 31 and 19\,pp above \emph{X w/o}, and within the range of \emph{X w/ WEAVER} and \emph{X w/ Beaver*}.
The p95 E2E latency stayed within the requirement (217 and 240\,ms), and with all methods, the non-VA UEs delivered at least 97\% of what they sent.

\begin{figure}[H]
    \setlength{\abovecaptionskip}{2pt}
    \centering
    \includegraphics[width=\linewidth]{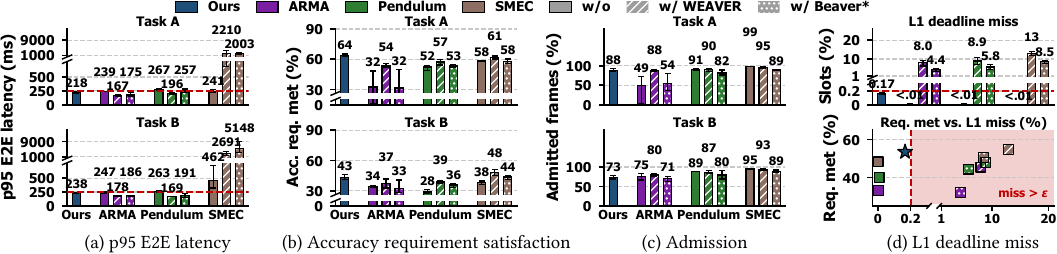}
    \caption{Performance under the dynamic network. The layout is the same as Fig.~\ref{fig:eval_static}.}
    \label{fig:eval_dynamic}
    \Description{}
    \vspace{-0.5\baselineskip}
\end{figure}

\subsection{Performance under Dynamic Network}
\label{sec:evaluation:dynamic}

In the dynamic network, the uplink delay of each UE can fluctuate due to dynamic wireless channels, so the time left for AI inference varies across UEs and over time.
\sysname{} kept its static-level performance, whereas the baselines lost latency or admission and still missed the L1 deadline (Fig.~\ref{fig:eval_dynamic}). The following two findings explain why.

\textbf{(1) The baselines cannot absorb the longer uplink delay.}
\emph{X w/o} has no room for the longer uplink delay on 8 AI SMs.
ARMA dropped 51\% of the Task A frames, so its satisfaction fell to 32\% (Fig.~\ref{fig:eval_dynamic}b, c), while Pendulum and SMEC kept most frames but exceeded the latency requirement at p95 (267\,ms for Pendulum in Task A and 462\,ms for SMEC in Task B; Fig.~\ref{fig:eval_dynamic}a).
\emph{X w/ WEAVER} and \emph{X w/ Beaver*} kept the L1 SMs near the smallest value of the table (about 9--10), so the VA method alone had to absorb the longer delay, and with the fixed SMEC configuration, both even exceeded 2\,s at p95.
\emph{ARMA w/ Beaver*} fared worst: the longer delay and its slowed AI batches (Fig.~\ref{fig:app_ai_slowdown}) dropped 46\% of the Task A frames, so its satisfaction stayed at 32\%, the same as ARMA w/o despite about far more AI SMs.
Their L1 deadline miss ratio was still far above $\epsilon$ (4.4--13\%; Fig.~\ref{fig:eval_dynamic}d).

\textbf{(2) \sysname{} adapts to the uplink delay of each UE.}
\sysname{} predicts the uplink delay of each UE every second from its power headroom, and it chooses the AI configurations and the SM split so that inference finishes within the remaining time.
Therefore, it kept the L1 deadline miss ratio (0.17\%) and the p95 E2E latency (218 and 238\,ms) at the static level, and its satisfaction (64.1\% for Task A and 43.0\% for Task B) was again the highest among the methods within $\epsilon$, up to 32 and 15\,pp above \emph{X w/o}.
Its satisfaction dropped by only 2.5 and 6.4\,pp from the static network, whereas \emph{SMEC w/ WEAVER} reached a higher Task B satisfaction (48\%) only by missing 13\% of the UL slots.

\begin{figure}[H]
    \setlength{\abovecaptionskip}{2pt}
    \vspace{-0.5\baselineskip}
    \centering
    \includegraphics[width=\linewidth]{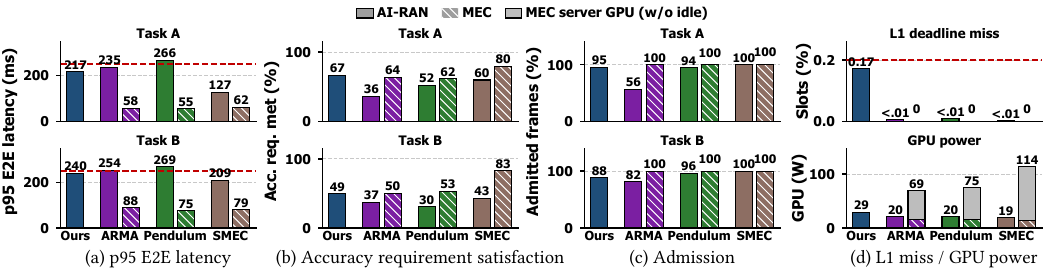}
    \caption{\sysname{} on AI-RAN vs.\ VA methods on MEC (static network).}
    \label{fig:app_mec}
    \Description{}
    \vspace{-0.5\baselineskip}
\end{figure}

\subsection{Comparison with VA Methods on MEC Platform}
\label{sec:evaluation:mec}

We also compare \sysname{}, in which L1 processing and AI inference share the GPU of one AI-RAN node, with MEC, in which AI inference runs on a GPU server outside the BS.
In the MEC setup, the video of the VA UEs goes through the gNB on the Spark and the backhaul to the MEC server (RTX PRO 6000, 188 SMs), which decodes the video and runs AI inference.
For the backhaul, we apply the one-way delay that we measured from the Spark to a cloud server in the same metropolitan area (1.75\,ms).
This setup favors MEC: the extra server is 3--10 times faster than 36 SMs of the Spark for heavy configurations, and it has no memory contention with L1 processing.

\textbf{(1) The extra server shortens the latency but barely raises the satisfaction of ARMA and Pendulum.}
All VA methods on MEC had a short p95 E2E latency (55--88\,ms) and almost no L1 deadline misses (Fig.~\ref{fig:app_mec}a, d).
However, ARMA and Pendulum stay at the lightest configuration that they estimate to meet the requirement, so even with the extra server, their satisfaction (62--64\% for Task A and 50--53\% for Task B) was similar to that of \sysname{} on AI-RAN GPU sharing (Fig.~\ref{fig:app_mec}b).

\textbf{(2) Higher satisfaction on MEC costs much more GPU power.}
SMEC uses the most accurate configuration that the MEC server can process at the peak load (x1280), so it had the highest satisfaction (80\% and 83\%).
However, this assumes a MEC server dedicated to VA, whereas a MEC server is shared by many applications in practice~\cite{zhang2026smec}: on the MEC server, SMEC drew about 1.7 times the GPU power of ARMA and Pendulum (97--103 vs.\ 53--61\,W above idle).
Thus, \sysname{} reached a satisfaction similar to that of ARMA and Pendulum on MEC with only about 40\% of their GPU power (29 vs.\ 69--75\,W, without the idle power of the MEC server; Fig.~\ref{fig:app_mec}d).

\subsection{Microbenchmarks}
\label{sec:evaluation:microbenchmark}

\begin{figure}[h]
    \setlength{\abovecaptionskip}{2pt}
    \newlength{\microH}
    \setlength{\microH}{0.132\linewidth}
    \begin{minipage}[t]{0.302\linewidth}
        \vspace{0pt}\centering
        \begin{minipage}[c][\microH][b]{\linewidth}\centering
            \includegraphics[width=\linewidth]{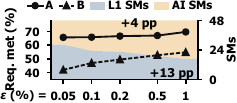}
        \end{minipage}
        \caption{Effect of $\epsilon$.}
        \label{fig:micro_eps}
        \Description{}
    \end{minipage}\hfill
    \begin{minipage}[t]{0.292\linewidth}
        \vspace{0pt}\centering
        \begin{minipage}[c][\microH][b]{\linewidth}\centering
            \includegraphics[width=\linewidth]{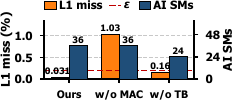}
        \end{minipage}
        \caption{Effect of slot TB bound.}
        \label{fig:micro_tb}
        \Description{}
    \end{minipage}\hfill
    \begin{minipage}[t]{0.37\linewidth}
        \vspace{0pt}\centering
        \captionof{table}{Search quality in 0.8\,s.}
        \label{tab:micro_overhead}
        \vspace{2pt}
        \begin{minipage}{\linewidth}
            \centering
            \scriptsize
            \setlength{\tabcolsep}{2.5pt}
            \renewcommand{\arraystretch}{0.95}
            \begin{tabular}{lrrr}
                \toprule
                Start from & Cand. & Similarity & Time \\
                \midrule
                Last decision & 17 & 81\% & 0.84\,s \\
                Highest configs & 24 & 48\% & 0.82\,s \\
                Lowest configs & 21 & 26\% & 0.90\,s \\
                \bottomrule
            \end{tabular}
        \end{minipage}
    \end{minipage}
    \vspace{-0.5\baselineskip}
\end{figure}

\textbf{$\epsilon$ sets the trade-off with one parameter.}
When we varied $\epsilon$ from 0.05\% to 1\%, \sysname{} kept the L1 deadline miss ratio below $\epsilon$ in all cases (0.047--0.93\%; Fig.~\ref{fig:micro_eps}).
A larger $\epsilon$ moved SMs from L1 processing (28 to 17 on average) to AI inference (20 to 31), so \sysname{} chose heavier AI configurations.
As a result, the satisfaction rose from 41.9\% to 54.8\% for Task B, whose AI computation is heavier, and from 65.6\% to 69.6\% for Task A, while the p95 E2E latency stayed near the requirement (212--251\,ms).

\hspace{-0.4cm}
\textbf{The slot TB bound makes the per-second SM split safe.}
The planner decides the SM split every second, but the slot TB changes in every slot.
To isolate the effect of $B$, we fix the AI configurations (four VA UEs; Task A m1280 and Task B m960 at 4\,Mbps) and $B$ (60\,kbit), and we compare two variants (Fig.~\ref{fig:micro_tb}).
\emph{w/o MAC} splits the SMs assuming $B$ but does not send $B$ to the scheduler, so the slot TB exceeded the capacity of its L1 SMs, and 1.03\% of UL slots missed the L1 deadline, about five times $\epsilon$.
\emph{w/o TB} sizes the L1 SMs for the largest slot TB in any slot, so it kept the misses within $\epsilon$ (0.16\%), but the AI SMs dropped from 36 to 24.
\sysname{} kept 36 AI SMs and 0.031\% misses, with the same non-VA throughput as without the bound (8.3 vs.\ 8.1\,Mbps).

\hspace{-0.4cm}
\textbf{Starting from the previous decision keeps the search near-optimal within one second.}
One candidate takes 111\,ms to evaluate on average, so the planner cannot evaluate all candidates within one second (C3).
Table~\ref{tab:micro_overhead} compares the greedy search within 0.8\,s with an offline full search, where similarity is the fraction of decisions that reach the optimal objective value.
Starting from the previous decision, the search evaluated at most 17 candidates and reached the optimal value in 81\% of the decisions.
Starting from the highest or the lowest configurations, it hit the time limit in 60\% and 93\% of the decisions, and the similarity dropped to 48\% and 26\%.
The previous decision works well because the optimal decision rarely moves far: it equaled the previous one in 52\% of the decisions, since two consecutive decisions share 9 of their 10 seconds of records.
\section{Related Work}
\label{sec:related_works}

\noindent\textbf{Video analytics on MEC platforms.}
VideoStorm and Chameleon profile the accuracy and compute cost of video configurations~\cite{zhang2017videostorm,jiang2018chameleon}. Senders adapt their rate to available bandwidth~\cite{zhang2018awstream,zhang2022casva}, filter frames at the camera~\cite{li2020reducto}, or encode selected regions at higher quality~\cite{du2020dds,chen2025deva,wu2026artic}.
JCAB jointly selects video configurations and upload bandwidth across streams~\cite{zhang2022jcab}, while Jellyfish adapts client inputs and server models to meet end-to-end latency targets~\cite{nigade2024jellyfish}.
Tutti and EdgeRIC use application state to schedule radio resources~\cite{xu2022tutti,ko2024edgeric}. ARMA selects the accuracy-feasible bitrate and model most likely to meet the deadline~\cite{yi2025arma}, while Pendulum selects a pair that meets the accuracy target at the lowest network and compute cost~\cite{yi2026pendulum}. SMEC lets the RAN and edge act independently on the each request’s remaining latency budget~\cite{zhang2026smec}.
CORA divides each request's latency budget among uplink, inference, and downlink, and allocates edge GPU SMs to inference requests~\cite{jin2025cora}. In \sysname{}, the GPU running inference also decodes the uplink carrying those frames.

\begingroup
\setlength{\columnsep}{7pt}
\setlength{\intextsep}{2pt}
\begin{wraptable}{r}{.48\linewidth}
\captionsetup{skip=2pt}
\caption{Comparison with related work.}
\label{tab:pulse-related-controls}
\centering
\scriptsize
\setlength{\tabcolsep}{1pt}
\renewcommand{\arraystretch}{0.89}
\setlength{\aboverulesep}{0.20ex}
\setlength{\belowrulesep}{0.25ex}
\begin{tabular}{@{}lcccccc@{}}
\toprule
System & \shortstack{Acc.\\target} & \shortstack{Enc.\\bitrate}
       & \shortstack{UL\\PRBs} & \shortstack{SM/MIG\\shares}
       & \shortstack{RAN/AI\\split} & \shortstack{L1--AI\\mem. ctrl.} \\
\midrule
Chameleon~\cite{jiang2018chameleon} & \ding{51} & \textendash & \textendash & \textendash & \textendash & \textendash \\
ARMA~\cite{yi2025arma} & \ding{51} & \ding{51} & \ding{51} & \textendash & \textendash & \textendash \\
Pendulum~\cite{yi2026pendulum} & \ding{51} & \ding{51} & \textendash & \textendash & \textendash & \textendash \\
CORA~\cite{jin2025cora} & \textendash & \textendash & \ding{51} & \ding{51} & \textendash & \textendash \\
SMEC~\cite{zhang2026smec} & \textendash & \textendash & \ding{51} & \textendash & \textendash & \textendash \\
iGniter~\cite{xu2023igniter} & \textendash & \textendash & \textendash & \ding{51} & \textendash & \textendash \\
YinYangRAN~\cite{loschiavo2024yinyangran} & \textendash & \textendash & \textendash & \ding{51} & \ding{51} & \textendash \\
CAORA~\cite{shah2025caora} & \textendash & \textendash & \textendash & \ding{51} & \ding{51} & \textendash \\
WEAVER~\cite{xue2026weaver} & \textendash & \textendash & \ding{51} & \ding{51} & \ding{51} & \textendash \\
Beaver~\cite{yao2026beaver} & \textendash & \textendash & \textendash & \ding{51} & \ding{51} & \ding{51} \\
\midrule
\textbf{\sysname{}} & \ding{51} & \ding{51} & \ding{51} & \ding{51} & \ding{51} & \ding{51} \\
\bottomrule
\end{tabular}
\end{wraptable}
\noindent\textbf{GPU sharing in AI-RAN.}
Virtualized RANs share cores across workloads~\cite{garikipati2016rtopex,foukas2021concordia,hidalgo2025aegisran}, adapt baseband pipelines to compute shortages~\cite{garcia2021nuberu}, or match radio scheduling to compute capacity~\cite{ayala2019vrain,loschiavo2024cloudric,kalia2025renc}.
AoRA serves inference on spare BS compute~\cite{kholmatov2025aora}, while YinYangRAN splits SMs between L1 and ML~\cite{loschiavo2024yinyangran}. CAORA adjusts MIG allocations with RAN load~\cite{shah2025caora}, while Yet et al.\ evaluate LLM inference on a fixed MIG partition~\cite{yet2026sla}.
WEAVER uses an L1-only profile to cap scheduled PRBs and gives spare SMs to training~\cite{xue2026weaver}. Beaver protects memory-intensive L1 phases by deferring ML memory accesses~\cite{yao2026beaver}.
Eunoia and ScaleRAN adapt GPU allocations at slot granularity~\cite{wu2026eunoia,hamard2026scaleran}.
By selecting each UE's video bitrate, \sysname{} also controls the offered uplink load.
\par\endgroup

\noindent\textbf{GPU interference and inference serving.}
GPU servers schedule inference requests to meet latency targets~\cite{shen2019nexus,gujarati2020clockwork,zhang2023shepherd}, and INFaaS selects model variants to meet accuracy and performance targets~\cite{romero2021infaas}.
The gpulet scheduler and iGniter size GPU shares and batches under interference~\cite{choi2022gpulet,xu2023igniter}. Orion schedules operators by their compute and memory demands~\cite{strati2024orion}.
Measurements on partitioned GPUs show that kernels on separate SMs can still contend for memory bandwidth~\cite{elvinger2025interference,mobaiyen2026partition}.
In \sysname{}, this contention limits the uplink bits L1 can decode by its deadline (\S\ref{sec:motivation}). To meet each UE's latency and accuracy targets, the planner selects video configurations, an SM split, and a slot TB bound that the MAC enforces.

\section{Discussion}
\label{sec:discussion}

\textbf{Generality.}
\sysname{} depends on the GPU and the AI application only through its offline profiles.
Moving to other GPUs needs only the two profiles of K1 to be measured again, and memory bandwidth contention has been reported on HBM-based GPUs~\cite{yao2026beaver}.
Other AI applications need only their accuracy table, latency by SMs, and memory bandwidth.
For VLMs, we measured the first two and their effect on L1 deadline misses (Appendix~\ref{app:generalization}), leaving the memory bandwidth profile and closed-loop runs to future work.

\hspace{-0.4cm}
\textbf{Scalability.}
The candidates per decision grow exponentially with the number of VA UEs and AI tasks (up to $3 \times 10^9$ for four VA UEs and two AI tasks), but the greedy search moves one VA UE by one step at a time, so the candidates it evaluates grow only linearly (\S\ref{sec:planner:search}).
Starting from the previous decision, it evaluated at most 17 candidates and reached the optimal objective in 81\% of the decisions (\S\ref{sec:evaluation:microbenchmark}).
For more VA UEs, the candidate evaluations, which are independent simulations, could run in parallel.
For multiple cells on one GPU, the L1 processing of each cell also uses memory bandwidth, so the L1 deadline miss table would also take the other cells' L1 bandwidth, and the planner would set the L1 SMs and $B$ of each cell.
The MAC scheduler of each cell still holds only its own $B$, so the per-slot side does not change.

\hspace{-0.4cm}
\textbf{Limitations.}
Our evaluation covers one cell on one GPU (DGX Spark) and seven smartphones with a constant downlink load.
The planner would also perform better if its simulation matched the real uplink more closely (e.g., the tail of the uplink delay).
Runtime accuracy calibration also costs GPU time and uplink capacity (about 20\% extra uplink data of the VA video), so adapting the measurement period to scene changes could keep the table closer to the truth at the same cost.
Finally, our Beaver* delays an AI kernel before launch if it would overlap with PUSCH processing, whereas the original~\cite{yao2026beaver} also pauses running AI kernels (Appendix~\ref{app:beaver}).
The original may miss fewer L1 deadlines but slows down AI inference further, so we expect VA methods with it to choose lighter AI configurations and meet the accuracy requirement even less often.

 \hspace{-0.4cm}
 \textbf{Deployment.}
 \sysname{} uses O-RAN components and interfaces: the planner runs as an xApp on the near-RT RIC and sends its decisions over E2 with E2SM-RC control messages.
 Adopting it needs two changes inside the BS, namely that the L1 driver reads the number of L1 SMs $S_R$ in every slot and that the MAC scheduler applies the slot TB bound $B$.
 The AI inference process needs an E2 node that receives the AI configuration and $S_k$, and the UEs run an app that follows the bitrate and accuracy measurement requests.

\section{Conclusion}
AI-RAN promises to serve robot video analytics at the BS, but sharing one GPU between L1 processing and AI inference is more than a matter of splitting SMs.
This paper showed that the decisions on the AI side set both how much slot TB L1 processing can finish by its deadline and how much it must handle, and that a single slot TB bound is enough to manage this coupling.
The bound allows a planner that acts every second and a MAC scheduler that acts every slot to cooperate without sharing any per-slot state.
On our testbed, \sysname{} kept L1 deadline misses at 0.17\%, cut them by 96--99\% compared with MEC methods combined with AI-RAN GPU sharing, and raised accuracy requirement satisfaction by up to 32 percentage points, whereas removing the MAC scheduler's enforcement of the bound raised the misses to about five times the target.

\section*{Ethics Statement}
We use the public SiT dataset~\cite{bae2023sit} under its license and record no new video of people; the phone traces contain only power headroom, with no personal information. This work does not raise other ethical concerns.
\bibliographystyle{ACM-Reference-Format}
\bibliography{references}

\appendix
\clearpage
\section{Greedy Search of the Planner}
\label{app:search}

Algorithm~\ref{alg:search} gives the full procedure of \textbf{Search} (\S\ref{sec:planner:search}).
It starts from the previous decision and first lowers the configurations of the UEs with the largest margins until \textbf{Evaluate} finds no violation.
It then raises the UE with the smallest margin, either alone or together with lowering a UE with a larger margin, until no UE can be raised or the search time reaches 0.8\,s.
If no decision meets all constraints, it returns the decision with the smallest weighted sum of violations (\S\ref{sec:design:goals}).

\begin{algorithm}[h]
    \footnotesize
    \caption{Greedy search of the planner (\S\ref{sec:planner:search}).}
    \label{alg:search}
    \begin{algorithmic}[1]
    \Require $\mathbf{c}(t-1)$, results of {\bf Observe}
    \Ensure $\mathbf{c}(t)$ and its $S_k$, $S_R$, $B$
    \Statex $m_u = \hat{a}_u(c_u) - A_u$: margin of VA UE $u$, $\mathrm{lower}(c)$, $\mathrm{raise}(c)$: one step down or up on the Pareto line, $\mathcal{D}$: VA UEs above their lightest configuration that meets $A_u$, $\textsc{Eval}$: {\bf Evaluate}
    \State $\mathbf{c} \gets \mathbf{c}(t-1)$ \Comment{lightest if the VA UEs changed}
    \While{$\textsc{Eval}(\mathbf{c})$ violates \textbf{and} $\mathcal{D} \neq \emptyset$}
        \State $d \gets \arg\max_{w \in \mathcal{D}} m_w$
        \State $c_d \gets \mathrm{lower}(c_d)$
    \EndWhile
    \If{$\textsc{Eval}(\mathbf{c})$ violates}
        \State \Return the decision with the least violation
    \EndIf
    \State $F \gets \emptyset$
    \While{$F \neq \mathcal{U}$ \textbf{and} search time $< 0.8$\,s}
        \State $u \gets \arg\min_{w \in \mathcal{U} \setminus F} m_w$
        \If{a higher $c'$ of $u$ passes $\textsc{Eval}$}
            \State $c_u \gets$ the lowest such $c'$
        \ElsIf{for some $d$, $\mathrm{raise}(c_u)$ and $\mathrm{lower}(c_d)$ pass $\textsc{Eval}$ and keep $m_d \ge m_u$}
            \State $c_u \gets \mathrm{raise}(c_u), c_d \gets \mathrm{lower}(c_d)$
        \Else
            \State $F \gets F \cup \{u\}$
        \EndIf
    \EndWhile
    \State \Return $\mathbf{c}$ and $\textsc{Eval}(\mathbf{c})$
    \end{algorithmic}
\end{algorithm}

\section{Our Implementation of Beaver*}
\label{app:beaver}

Beaver~\cite{yao2026beaver} protects L1 processing with two mechanisms, an SM sizer and a memory bandwidth guard, and our implementation differs from the original in both.
Like the original, it does not limit the PRBs or the slot TB, and the VA method still chooses the AI configuration.

\hspace{-0.4cm}
\textbf{SM sizer.}
In every slot, the original Beaver chooses the fewest SMs with which L1 processing meets the deadline for the scheduled work, and it moves both L1 processing and AI inference to the matching pair of green contexts.
Our implementation chooses the L1 SMs of every slot in the same way, from the table measured with L1 processing alone (Fig.~\ref{fig:motiv_ran_sm}a), which WEAVER also uses.
However, AI inference runs on PyTorch, which cannot move its kernel launches to another green context in every slot.
Thus, we set the AI SMs every second to the SMs that the largest L1 SMs of the last second leave.
The table gives our cell only 4--6 PUSCH SMs, so AI inference loses at most 2 SMs by this.

\hspace{-0.4cm}
\textbf{Memory bandwidth guard.}
The original Beaver sets a shared flag while L1 kernels run their memory-intensive phases (e.g., soft demapping and de-rate matching).
It also inserts checks of the flag into the memory-intensive code of AI kernels at the PTX level, so even a running AI kernel backs off.
We could not do the same.
Most AI kernels come from libraries that ship little or no PTX (PyTorch, cuDNN, and cuBLAS), and when we inserted the check into the AI kernels at the binary level with NVBit~\cite{villa2019nvbit}, a YOLO26m batch took 195--653\,ms instead of 40\,ms even with the flag off.
Thus, our implementation checks the flag at kernel boundaries.
L1 sets the flag when the data of a UL slot arrive and clears it when the PUSCH processing of the slot ends, so the flag covers all of PUSCH processing, not only its memory-intensive phases.
Before each AI kernel launches, the GPU stream of AI inference waits until the flag is clear.
In the static network, the flag was on for about 23\% of the time.
However, an AI kernel that has already started when the flag is set keeps running, so its memory traffic can still overlap with PUSCH processing.

Therefore, our implementation pauses AI inference less than the original Beaver, which also stops running AI kernels.
Even so, it made one AI batch 1.6--2.1 times as long as with AI inference alone, whereas it was 1.1--1.2 times with the other methods (Fig.~\ref{fig:app_ai_slowdown}).
The original Beaver pauses AI inference more often, so it would slow down AI inference even further.

\begin{figure}[H]
    \setlength{\abovecaptionskip}{2pt}
    \centering
    \includegraphics[width=\linewidth]{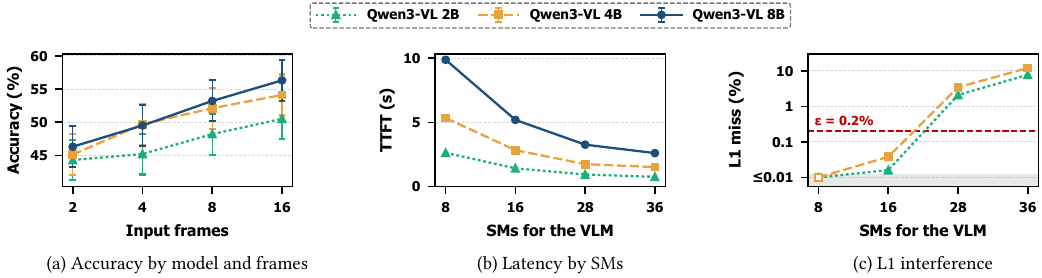}
    \caption{The three planner inputs for Qwen3-VL.}
    \label{fig:app_vlm}
    \Description{}
\end{figure}

\section{Generality to Vision-Language Models}
\label{app:generalization}
\label{app:genai}

The planner of \sysname{} needs three inputs: the accuracy table by AI configuration, the AI inference latency by the SMs given to AI, and the effect of AI inference on L1 processing.
These inputs are not specific to detection models.
Fig.~\ref{fig:app_vlm} measures them for VLMs that answer questions about videos (Qwen3-VL 2B, 4B, and 8B), where the AI configuration is the model size and the number of input frames.

\hspace{-0.4cm}
\textbf{Accuracy table.}
On 1,000 temporal questions of Perception Test~\cite{patraucean2023perception} (three choices each), more input frames, from 2 to 16, raised the accuracy from 44.3\% to 50.5\% for 2B and from 46.3\% to 56.3\% for 8B (Fig.~\ref{fig:app_vlm}a, 95\% interval; RTX PRO 6000, VLM alone).
As with YOLO26, a smaller model with more frames can approach the accuracy of a larger model (e.g., 54.1\% for 4B with 16 frames vs.\ 53.2\% for 8B with 8 frames), so there is a trade-off between accuracy and GPU cost.

\hspace{-0.4cm}
\textbf{Latency by SMs and the effect on L1 processing.}
On DGX Spark, fewer SMs for the VLM, from 36 to 8, increased the time to the first token (excluding the server queue wait) from 2.6\,s to 9.9\,s for 8B, from 1.5\,s to 5.3\,s for 4B, and from 0.75\,s to 2.6\,s for 2B (Fig.~\ref{fig:app_vlm}b; VLM alone without L1 processing, four users, 8 input frames).
Conversely, next to the L1 processing of one cell, more SMs for the VLM, from 8 to 36 (L1 takes the rest), raised the L1 deadline miss from at most 0.01\% to 7.8\% for 2B and from at most 0.01\% to 12.1\% for 4B (Fig.~\ref{fig:app_vlm}c).
On the same SMs, a larger model raised the L1 deadline miss more (2.1\% for 2B vs.\ 3.5\% for 4B on 28 SMs).
Thus, for VLMs as well, the SMs given to AI and the AI configuration change both the AI latency and the L1 deadline miss, and \sysname{} can decide with these tables in the same way.
However, 8B did not fit in the GPU memory of DGX Spark next to the cell, so we could not measure its L1 deadline miss.
We leave the memory bandwidth profile of VLMs and closed-loop runs with VLMs to future work.

\section{Results of Each Scenario Phase}
\label{app:phase}

Table~\ref{tab:app_phase} gives the results of \S\ref{sec:evaluation:static} and \S\ref{sec:evaluation:dynamic} for each phase of the scenario (\S\ref{sec:evaluation:setup}).

\begin{table}[H]
\centering
\scriptsize
\setlength{\tabcolsep}{1.8pt}
\caption{Per phase results under the static (left) and dynamic (right) network (mean over runs). Phases: AI load (30--150\,s), UL load (150--300\,s), both (300--450\,s), and light load (450--600\,s). Task B joins at 300\,s. Non-VA: share of the packets sent by the three non-VA UEs that reached the server.}
\label{tab:app_phase}
\resizebox{\textwidth}{!}{%
\begin{tabular}{llrrrrrrrr@{\hspace{4pt}}rrrrrrrr}
\toprule
 & & \multicolumn{8}{c}{Static network} & \multicolumn{8}{c}{Dynamic network} \\
\cmidrule(lr){3-10}\cmidrule(lr){11-18}
 & & \multicolumn{2}{c}{p95 E2E (ms)} & \multicolumn{2}{c}{Acc. met (\%)} & \multicolumn{2}{c}{Adm. (\%)} & L1 miss & Non-VA & \multicolumn{2}{c}{p95 E2E (ms)} & \multicolumn{2}{c}{Acc. met (\%)} & \multicolumn{2}{c}{Adm. (\%)} & L1 miss & Non-VA \\
\cmidrule(lr){3-4}\cmidrule(lr){5-6}\cmidrule(lr){7-8}\cmidrule(lr){11-12}\cmidrule(lr){13-14}\cmidrule(lr){15-16}
Method & Phase & A & B & A & B & A & B & (\%) & (\%) & A & B & A & B & A & B & (\%) & (\%) \\
\midrule
\textbf{\sysname{}} & AI & 147 & -- & 64.6 & -- & 99.2 & -- & 0.12 & 100.0 & 184 & -- & 61.0 & -- & 90.2 & -- & 0.10 & 100.0 \\
 & UL & 175 & -- & 70.0 & -- & 99.7 & -- & 0.19 & 100.0 & 185 & -- & 67.8 & -- & 91.3 & -- & 0.18 & 98.3 \\
 & Both & 247 & 249 & 61.2 & 40.4 & 86.4 & 82.9 & 0.23 & 100.0 & 243 & 247 & 58.6 & 35.2 & 79.8 & 62.5 & 0.23 & 100.0 \\
 & Light & 195 & 200 & 73.2 & 66.6 & 98.0 & 97.6 & 0.14 & 100.0 & 210 & 203 & 71.8 & 57.5 & 96.5 & 93.0 & 0.14 & 100.0 \\
\midrule
\textbf{ARMA} & AI & 235 & -- & 47.4 & -- & 70.8 & -- & $<$0.01 & 100.0 & 241 & -- & 33.7 & -- & 48.2 & -- & $<$0.01 & 100.0 \\
 & UL & 229 & -- & 35.6 & -- & 51.5 & -- & $<$0.01 & 100.0 & 236 & -- & 35.0 & -- & 49.7 & -- & $<$0.01 & 98.9 \\
 & Both & 250 & 268 & 29.5 & 34.9 & 47.0 & 74.4 & 0.02 & 100.0 & 250 & 261 & 28.3 & 31.6 & 43.7 & 67.6 & $<$0.01 & 100.0 \\
 & Light & 194 & 207 & 32.2 & 40.3 & 60.9 & 95.7 & $<$0.01 & 100.0 & 210 & 201 & 33.7 & 38.9 & 60.0 & 88.9 & $<$0.01 & 100.0 \\
\midrule
\textbf{ARMA w/ WEAVER} & AI & 144 & -- & 57.8 & -- & 98.1 & -- & 9.7 & 100.0 & 181 & -- & 54.0 & -- & 87.3 & -- & 6.5 & 99.7 \\
 & UL & 117 & -- & 61.5 & -- & 98.4 & -- & 12.0 & 100.0 & 148 & -- & 55.6 & -- & 87.7 & -- & 6.5 & 96.0 \\
 & Both & 195 & 199 & 55.3 & 44.2 & 90.3 & 90.0 & 19.3 & 99.9 & 191 & 205 & 51.8 & 34.6 & 82.3 & 70.3 & 13.9 & 99.8 \\
 & Light & 56 & 73 & 51.8 & 43.8 & 100.0 & 100.0 & 6.4 & 100.0 & 107 & 120 & 53.6 & 42.2 & 99.4 & 97.0 & 4.8 & 100.0 \\
\midrule
\textbf{ARMA w/ Beaver*} & AI & 205 & -- & 55.7 & -- & 92.8 & -- & 5.6 & 100.0 & 159 & -- & 34.2 & -- & 56.1 & -- & 2.3 & 100.0 \\
 & UL & 190 & -- & 58.5 & -- & 95.6 & -- & 5.7 & 95.6 & 163 & -- & 36.0 & -- & 58.0 & -- & 2.6 & 91.9 \\
 & Both & 231 & 167 & 52.0 & 40.8 & 87.3 & 94.8 & 13.1 & 100.0 & 199 & 206 & 27.8 & 29.5 & 48.0 & 61.2 & 8.0 & 99.3 \\
 & Light & 111 & 95 & 43.5 & 45.9 & 78.6 & 97.9 & 5.1 & 95.4 & 130 & 128 & 26.5 & 38.4 & 54.1 & 89.4 & 4.3 & 99.5 \\
\midrule
\textbf{Pendulum} & AI & 285 & -- & 53.1 & -- & 93.3 & -- & $<$0.01 & 100.0 & 321 & -- & 53.4 & -- & 88.9 & -- & $<$0.01 & 100.0 \\
 & UL & 287 & -- & 56.7 & -- & 93.0 & -- & $<$0.01 & 100.0 & 279 & -- & 56.5 & -- & 91.3 & -- & $<$0.01 & 98.9 \\
 & Both & 257 & 283 & 45.9 & 29.2 & 93.7 & 94.0 & 0.02 & 100.0 & 247 & 273 & 46.4 & 25.9 & 89.3 & 84.5 & 0.01 & 100.0 \\
 & Light & 207 & 214 & 53.9 & 32.9 & 99.4 & 99.3 & $<$0.01 & 100.0 & 203 & 224 & 53.3 & 31.0 & 98.4 & 97.1 & $<$0.01 & 100.0 \\
\midrule
\textbf{Pendulum w/ WEAVER} & AI & 162 & -- & 57.7 & -- & 97.4 & -- & 11.7 & 100.0 & 228 & -- & 60.1 & -- & 95.3 & -- & 7.4 & 100.0 \\
 & UL & 130 & -- & 60.2 & -- & 98.4 & -- & 11.9 & 99.7 & 215 & -- & 58.7 & -- & 86.7 & -- & 10.0 & 91.6 \\
 & Both & 149 & 170 & 59.0 & 43.6 & 98.5 & 98.2 & 17.0 & 100.0 & 158 & 184 & 52.9 & 37.4 & 85.7 & 81.7 & 11.7 & 99.9 \\
 & Light & 100 & 101 & 65.8 & 38.3 & 99.8 & 99.7 & 12.1 & 100.0 & 129 & 130 & 58.7 & 41.4 & 98.9 & 97.1 & 6.1 & 100.0 \\
\midrule
\textbf{Pendulum w/ Beaver*} & AI & 243 & -- & 56.4 & -- & 89.7 & -- & 4.6 & 96.0 & 294 & -- & 53.2 & -- & 83.4 & -- & 4.3 & 100.0 \\
 & UL & 250 & -- & 63.3 & -- & 98.1 & -- & 6.5 & 94.9 & 282 & -- & 58.1 & -- & 79.5 & -- & 5.0 & 87.1 \\
 & Both & 195 & 157 & 54.1 & 41.4 & 97.2 & 98.2 & 11.5 & 100.0 & 207 & 203 & 48.7 & 32.3 & 78.6 & 75.6 & 7.6 & 99.5 \\
 & Light & 145 & 119 & 59.3 & 45.0 & 98.4 & 98.6 & 7.5 & 100.0 & 171 & 159 & 52.3 & 42.0 & 88.9 & 87.4 & 5.8 & 99.6 \\
\midrule
\textbf{SMEC} & AI & 79 & -- & 58.3 & -- & 100.0 & -- & $<$0.01 & 100.0 & 183 & -- & 57.2 & -- & 99.2 & -- & $<$0.01 & 100.0 \\
 & UL & 72 & -- & 62.4 & -- & 100.0 & -- & $<$0.01 & 100.0 & 263 & -- & 60.3 & -- & 99.1 & -- & $<$0.01 & 98.7 \\
 & Both & 158 & 224 & 58.9 & 42.7 & 100.0 & 99.3 & $<$0.01 & 100.0 & 418 & 796 & 56.7 & 36.5 & 97.8 & 93.4 & $<$0.01 & 100.0 \\
 & Light & 75 & 100 & 58.9 & 42.9 & 100.0 & 100.0 & $<$0.01 & 100.0 & 129 & 161 & 58.2 & 42.0 & 99.5 & 99.5 & $<$0.01 & 100.0 \\
\midrule
\textbf{SMEC w/ WEAVER} & AI & 72 & -- & 65.3 & -- & 100.0 & -- & 13.9 & 100.0 & 244 & -- & 64.3 & -- & 98.9 & -- & 7.6 & 100.0 \\
 & UL & 74 & -- & 70.5 & -- & 100.0 & -- & 18.5 & 99.7 & 1536 & -- & 64.4 & -- & 96.3 & -- & 13.1 & 93.3 \\
 & Both & 136 & 184 & 66.9 & 59.1 & 99.7 & 99.5 & 27.8 & 99.9 & 4439 & 3103 & 54.0 & 41.7 & 89.4 & 89.2 & 21.3 & 95.4 \\
 & Light & 71 & 95 & 69.5 & 62.8 & 100.0 & 100.0 & 11.0 & 100.0 & 311 & 1672 & 45.0 & 59.3 & 99.5 & 99.1 & 8.5 & 100.0 \\
\midrule
\textbf{SMEC w/ Beaver*} & AI & 137 & -- & 64.5 & -- & 99.3 & -- & 6.7 & 100.0 & 1660 & -- & 57.4 & -- & 94.0 & -- & 5.1 & 100.0 \\
 & UL & 133 & -- & 70.3 & -- & 99.7 & -- & 8.1 & 100.0 & 1554 & -- & 63.5 & -- & 93.7 & -- & 5.9 & 92.3 \\
 & Both & 524 & 296 & 64.0 & 57.7 & 95.2 & 99.0 & 18.7 & 100.0 & 3659 & 6552 & 49.4 & 36.6 & 77.2 & 84.6 & 15.0 & 96.4 \\
 & Light & 129 & 104 & 68.9 & 61.7 & 99.6 & 99.8 & 7.0 & 100.0 & 597 & 882 & 64.0 & 56.4 & 96.8 & 98.3 & 7.1 & 99.9 \\
\bottomrule
\end{tabular}}
\end{table}

\subsection{Static network}
Each phase puts a different load on L1 processing and AI inference (\S\ref{sec:evaluation:setup}).
Hence, the SM split and $B$ that meet both the L1 deadline and the accuracy requirement also change from phase to phase.

\textbf{(1) AI load phase.}
Task A requires an accuracy of 0.92, so it needs heavy AI configurations (only 5 of the 36 meet it in the accuracy table).
\emph{X w/o} runs AI inference on only 8 SMs, where heavy configurations do not finish in time.
Thus, ARMA dropped 29\% of the frames, and Pendulum exceeded the latency requirement (285\,ms).
\emph{X w/ WEAVER} gave AI inference far more SMs, but it sized L1 processing without considering the memory bandwidth of these heavy models, so 9.7--13.9\% of UL slots missed the L1 deadline.
In contrast, \sysname{} moved SMs to AI inference and lowered $B$ instead, since the UL load was light in this phase.
Thus, Task A met its requirement in 64.6\% of the frames with 0.12\% misses.

\textbf{(2) UL load phase.}
The non-VA UEs double their rate, so the actual slot TB grows.
\emph{X w/ WEAVER} sizes L1 processing for this larger UL load but still does not consider the memory bandwidth of AI inference, so its misses rose to 11.9--18.5\%.
In contrast, \sysname{} gave L1 processing more SMs instead of lowering $B$, because a lower $B$ would delay the uplink.
Thus, the p95 E2E latency stayed at 175\,ms, and Task A reached 70.0\%, the highest among the methods within $\epsilon$.

\textbf{(3) Both phase.}
The two AI tasks use more memory bandwidth during PUSCH processing, so \emph{X w/ WEAVER} had its most misses in this phase (17.0--27.8\%).
SMEC keeps the configuration that it chose for the peak load, so with Beaver*, the held AI kernels of both tasks delayed Task A to 524\,ms at p95.
In contrast, \sysname{} gave L1 processing even more SMs and Task B a light model.
So, the p95 E2E latency stayed within the requirement (247 and 249\,ms), although some frames were dropped (admission 86.4\% and 82.9\%).
The L1 deadline miss ratio exceeded $\epsilon$ in this phase (0.23\%).
However, $\epsilon_{\mathrm{now}}$ is lowered to make up for the excess (\eqref{eq:eps_now}), so the miss ratio over the whole run stayed at 0.17\%.

\textbf{(4) Light phase.}
With two fewer VA UEs, AI inference uses less memory bandwidth and the UL traffic is lower, so L1 processing needs fewer SMs.
\sysname{} moved these SMs from L1 processing to AI inference (from 27 to 21 L1 SMs in Fig.~\ref{fig:eval_timeline}) and chose heavier AI configurations.
As a result, its satisfaction rose by 12.0\,pp for Task A and 26.2\,pp for Task B from \emph{Both} (to 73.2\% and 66.6\%), while the other methods gained at most 8.0 and 5.4\,pp.

\subsection{Dynamic network}
The \emph{AI load} and \emph{Light} phases showed the same trends as in the static network.
Thus, we focus on the other two phases, where the channel changes matter the most.

\textbf{(1) UL load phase.}
When the channel of a UE gets worse, its power headroom limits the PRBs that it can get, so its uplink delay grows.
SMEC keeps its fixed bitrate even for this UE, so the frames pile up in its UL buffer.
Hence, its p95 E2E latency for Task A grew from 72\,ms in the static network to 263\,ms, and to more than 1.5\,s with WEAVER or Beaver*.
ARMA met the latency requirement only by dropping about half of the frames (admission 49.7\%), and Pendulum exceeded the requirement (279\,ms).
In contrast, \sysname{} applies the PRB limit of each UE from its power headroom to the uplink slot simulation, so it predicts the longer uplink delay.
Since the lower MCS also shrinks the actual slot TB, it gave AI inference more SMs than in the static network (27.7 vs.\ 25.6 on average), so that inference finishes in time.
As a result, the p95 E2E latency stayed at 185\,ms, and Task A reached 67.8\%, the highest among the methods within $\epsilon$.

\textbf{(2) Both phase.}
Two Task B UEs join, so four VA UEs send frames, and their uplink delays differ by UE and change over time with their channels.
Therefore, the time left for AI inference also differs by UE, so the AI configuration must be chosen for each UE and updated as its channel changes.
At the same time, the SM split and $B$ must keep the L1 deadline under the memory bandwidth of the two AI tasks.
\emph{ARMA w/o} dropped the frames that would be late, so it admitted only 43.7\% of the Task A frames.
SMEC kept its fixed bitrate even for the UEs with worse channels, so their frames piled up in the UL buffer and the E2E latency grew further.
Hence, its p95 E2E latency reached 418 and 796\,ms even in \emph{SMEC w/o}, and 4.4 and 3.1\,s in \emph{SMEC w/ WEAVER}.
\emph{X w/ WEAVER} gave AI inference more SMs without considering this memory bandwidth, so it missed 11.7--21.3\% of UL slots.
With Beaver*, AI inference is also paused often on top of the longer uplink delay, so \emph{SMEC w/ Beaver*} reached 3.7 and 6.6\,s at p95, and \emph{ARMA w/ Beaver*} dropped 52\% of the Task A frames.
In contrast, \sysname{} predicts the uplink delay of each UE with the uplink slot simulation (\S\ref{sec:planner:evaluate}) and chooses its AI configuration so that inference finishes in time.
In addition, $B$ limits the L1 deadline misses that the memory bandwidth of the two AI tasks would cause.
As a result, it kept the p95 E2E latency within the requirement (243 and 247\,ms) and the L1 deadline miss ratio near $\epsilon$ (0.23\%), and Task A reached 58.6\%, the highest among the methods within $\epsilon$.

\end{document}